\documentclass[a4paper]{article}
\usepackage[utf8]{inputenc}
\usepackage[T2A]{fontenc}
\usepackage{amsmath}
\usepackage{amsfonts}
\usepackage{amssymb}
\usepackage[left=15mm, top=15mm, right=15mm, bottom=15mm, nohead]{geometry}
\usepackage{asymptote}
\usepackage{tcolorbox}
\usepackage{graphicx}
\usepackage{cancel}
\usepackage[boxsize=1.1em]{ytableau}
\usepackage{hyperref}

\newcommand{\ad}{\mathrm{ad}}
\newcommand{\Spin}{\mathrm{Spin}}
\newcommand{\rank}{\mathrm{rank}}

\newcommand{\halfbox}{\text{\hspace{-5.5pt}\raisebox{-3.7pt}{\scalebox{0.86}[1.72]{$\square$}}}}

\renewcommand{\[}{\begin{equation}}
\renewcommand{\]}{\end{equation}}

\newsavebox{\asydetbox}

\title{Spinor--of--adjoint representations in Vogel's theory}
\author{P. Suprun\footnote{suprun.pa@phystech.edu}\\ \textit{\small Moscow Institute of Physics and Technology}}
\date{}

\begin{document}

\maketitle

\begin{abstract}
  Seeking to extend the domain of applicability of Vogel's universality theory, we define and study the class of representations ``which to adjoint are what spinors are to vectors''. Turns out the irreducible decompositions of such representations have a very special form: they contain just one type of irreducible component, but with exponentially large multiplicity. We explain these properties by universality--related methods.
\end{abstract}

\section{Introduction}

Vogel's universality theory\cite{Vogel-universal,Vogel-diagrams} is a relatively recent approach to the study of simple Lie algebras, covering both their classification and significant part of representation theory. Three most common manifestations of universality are
\begin{itemize}
\item \textit{$(\alpha,\beta,\gamma)$--formulas} that express various representation--theoretic quantities (such as dimensions and Casimir eigenvalues) of interest through three \textit{universal parameters}, conventionally denoted by the first three Greek letters. Different combinations of values of these parameters labels different simple Lie algebras and therefore serve as an alternative to Cartan--style notation $(A \div E)_{\text{rank}}$. For example, the dimension of a Lie algebra itself is expressed by a formula
  \[ - \frac{(\alpha  + 2 \beta + 2\gamma)(2\alpha + \beta + 2\gamma)(2\alpha + 2\beta + \gamma)}{ 2 \alpha \beta \gamma} \]
\item \textit{Universal decompositions} into irreducibles that are sometimes admitted by certain representations of simple Lie algebras . In the most cases, such representations are related to adjoint representation in some way (for example, it may be known how to obtain such a representation by decomposition of tensor products). For example, Vogel himself obtained such a decomposition for the tensor square of adjoint representation:
  \[ \mathfrak{g} \otimes \mathfrak{g} = \bullet \oplus X_2 \oplus \mathfrak{g} \oplus Y_2 \oplus Y_2' \oplus Y_2'' \]
  Here, for each simple Lie algebra $\mathfrak{g}$ $X_2$ and $Y$'s are some specific representations (modulo some important nuances), but the shape of decomposition is independent of the choice of $\mathfrak{g}$.
\item Sometimes these universal decompositions can be fleshed out by \textit{universal projectors}. A projector onto irreducible subrepresentation, or more generally an invariant tensor in some tensor product of representations is considered universal if it is expressed through structure constants of the initial Lie algebra (by contractions and other invariant operations). It is clear that such formulas are applicable to all (semi)simple Lie algebras, which perhaps explains the term ``universality''.
\end{itemize}
In this mini--list, the ``signs of universality'' are listed from the most popular to less popular ones, but the intrinsic logic often goes the opposite way: from universal projectors decompositions are extracted and in turn give rise to $(\alpha,\beta,\gamma)$--formulas. We therefore turn our attention to universal decompositions of adjoint--adjacent representations.

A well--known property of tensor powers of adjoint representations (in fact, understood right this holds for tensor powers of any representation) is that the irreducible decompositions of such representations are refinements of the irreducible decompositions of tensor powers of $\ydiagram{1}$ --- the fundamental representation of $sl(\dim \mathfrak{g}) \stackrel{def}{\equiv} sl(\mathfrak{g})$. This is best explained on an example. The terms of universal decomposition of $\mathfrak{g} \otimes \mathfrak{g}$ are naturally grouped into
\[ \ad \otimes \ad = \left(\bullet \oplus Y_2 \oplus Y_2' \oplus Y_2''\right) \oplus \left(\mathfrak{g} \oplus X_2 \right) \]
In this formula, the first pair of brackets encloses the terms coming from the decomposition of symmetric square $S^2 \mathfrak{g}$, while the second pair of brackets encloses the terms coming from antisymmetric square $\bigwedge{}^2\mathfrak{g}$. We say this decomposition follows the familiar $sl(n)$ decomposition:
\[ \ydiagram{1} \otimes \ydiagram{1} = \ydiagram{2} \oplus \ydiagram{1,1} \]
Therefore, the representation $\ad \otimes \ad $ first splits into symmetric and antisymmetric pieces, and then these pieces decompose further into irreducible parts. Actually, the trailblazing work \cite{Vogel-universal}, which established this decomposition, did so by passing to $\ydiagram{2}$ and $\ydiagram{1,1}$ subrepresentations.

This phenomenon is easy to explain, almost tautologically so. Adjoint action puts a $\dim (\mathfrak{g}) \times \dim (\mathfrak{g})$--matrix $\ad(x)$ into correspondence with every element $x \in \mathfrak{g}$. This matrix $\ad(x)$ is naturally a member of $sl(\mathfrak{g})$; therefore, all the matrices of the form $\ad(x)$, with elements $x$ ranging over $\mathfrak{g}$, constitute a copy of $\mathfrak{g}$ inside $sl(\mathfrak{g})$, that is, a $\mathfrak{g}$--subalgebra $\ad(\mathfrak{g}) \subseteq sl(\mathfrak{g})$. The ``larger'' algebra $sl(\mathfrak{g})$ acts on $\ad \otimes \ad$ by the representation $\ydiagram{1} \otimes \ydiagram{1}$; therefore it leaves two irreducible subspaces $\ydiagram{2}$ and $\ydiagram{1,1}$ separated. But a ``smaller'' $\mathfrak{g}$--subalgebra cannot mix up the irreducible subspaces that are left unmixed by a larger algebra. From this perspective, we can say that universality theory studies the representation--theoretic effects of symmetry breaking from $sl(\mathfrak{g})$ to its $\ad(\mathfrak{g})$ subalgebra.

In fact, somewhat more delicate properties of tensor powers of adjoint can be predicted if we just refine this easy logic a little bit. Recall that, for (semi)simple Lie algebras, adjoint actions of all the elements preserve the Killing metric. Therefore, the adjoint representation embeds an algebra $\mathfrak{g}$ not directly into an algebra $sl(\mathfrak{g})$ of linear self--transformations, but into a smaller algebra $so(\dim(\mathfrak{g})) \stackrel{def}{\equiv} so(\mathfrak{g})$ of orthogonal self--transformations (with respect to Killing metric):

\[ \ad(\mathfrak{g}) \subseteq so(\mathfrak{g}) \subseteq sl(\mathfrak{g})\]

Just like in the previous case, this inclusion implies that the decompositions of tensor powers of adjoint representations must follow the decompositions of tensor powers of the fundamental representations belonging to $so(\mathfrak{g})$. The decompositions of tensor powers in orthogonal setting are finer then the corresponding decompositions in $sl(\mathfrak{g})$ setting; they present an intermediate step between $sl(\mathfrak{g})$--decompositions and $\mathfrak{g}$--decompositions (so we deal with ``symmetry breaking in stages''). The easiest example of that is the archetypal decomposition of $S^2 \mathfrak{g}$ due to Vogel:
\[ S^2 \mathfrak{g} = \bullet \oplus Y_2 \oplus Y_2' \oplus Y_2''\]
Here, the separation of the trivial component $\bullet$ is a manifestation of $so(\mathfrak{g})$ decomposition
\[ S^2 \ydiagram{1} = \ydiagram{2}_{sl(n)} = \bullet_{so(n)} \oplus \ydiagram{2}_{so(n)}\]
It is a commonplace knowledge that the separated trivial component is spanned by quadratic invariant, the Killing metric. $\ydiagram{2}_{so(n)}$ matches the sum $Y_1 \oplus Y_2' \oplus Y_2''$.

%A more difficult example can be given. In the work \cite{AIKM}, universal decomposition of $\ydiagram{2,2}$ fragment in $\mathfrak{g}^{\otimes 4}$ was obtained:
%\[\begin{aligned}
%\ydiagram{2,2} (\mathfrak{g}) = 2 \bullet  \oplus E \oplus E'\oplus E''\oplus J \oplus J' \oplus J''\oplus \mathbb{X}_3\oplus\mathbb{Z}_3 \oplus 2 X_2 \oplus H \oplus H' \oplus H ''\oplus  \mathbb{N} \\ 4 Y_2 \oplus 4 Y_2' \oplus 4 Y_2''  \oplus
%B \oplus B' \oplus B'' \oplus 2 C \oplus 2 C' \oplus 2 C'' \oplus D \oplus D' \oplus D''\oplus D''' \oplus D'''' \oplus D'''''
%\end{aligned}\]
%For orthogonal algebras, the $sl$--irreducible representation $\ydiagram{2,2}$ splits into the following parts:
%\[ \ydiagram{2,2}_{sl(n)} = \ydiagram{2,2}_{so(n)} \oplus \ydiagram{2}_{so(n)} \oplus \bullet_{so(n)}\]
%Therefore, in this impressive formula, the parts
%\[ 1 \times \bullet \]
%and
%\[ 1 \times (Y_2 \oplus Y_2' \oplus Y_2'') \]
%could be predicted just from orthogonality of adjoint. (This does not look very substantial, and probably is not, but under the hood such decompositions actually carry a lot of similar reasons that just work out in a more tricky fashion)

Actually, we argue that the ``intermediate orthogonal algebras'' of adjoint representations can be put to a bolder use. The most intriguing property of orthogonal family of algebras and groups is that, unlike the $sl(n)$ algebras and groups, they possess a branch of representations --- \textit{spinor--sector representations} --- that cannot be obtained from fundamental representations by tensor operations. We have previously seen that universal properties of adjoint representations are closely related to representations of $so(\mathfrak{g})$ algebras containing $\mathfrak{g}$ as image of adjoint. Therefore, the following question seems natural:

\textbf{(Informal) question:} do spinor--sector representations of $so(\mathfrak{g})$ have any universality properties?

In this paper, we investigate into this question (mostly by case analysis). We consider the simplest case of spinor--sector representations, the basic spinor representation. In terms of algebra $\mathfrak{g}$, such representations are related to adjoint representation in the same way the representation $\Spin_{so(n)}$ is related to the representation $\ydiagram{1}_{so(n)}$. We dub such representations \textit{spinor--of--adjoint representations}. A more precise definition is as follows. 

\subsection{Reference material: definition of spinor--of--adjoint representations}

Consider a simple Lie algebra $\mathfrak{g}$. It possesses a non--degenerate Killing metric, $\text{kill}: \mathfrak{g} \otimes \mathfrak{g} \rightarrow \mathbb{C}$, and can therefore be regarded as an inner product vector space with extra structure. Consider it isometry algebra, i.e. the space of antisymmetric linear maps $(\mathfrak{g},\text{kill}) \rightarrow (\mathfrak{g}, \text{kill})$. It is a matrix Lie algebra of orthogonal type, and we denote it by $so(\mathfrak{g})$. (A more pedantic way to denote this algebra would be $so_\text{kill}(\mathfrak{g})$, but this looks like a notation overkill.) We notice that for every element $x \in \mathfrak{g}$ the adjoint action $\ad(x): a \mapsto [x,a] $ is antisymmetric with respect to $k$, and therefore $\ad(x) \in so(\mathfrak{g})$.

Now construct a spinor representation $\Spin$ of $so(\mathfrak{g})$ just like of any other orthogonal algebra $so(\dim \mathfrak{g})$; let element $A \in so(\mathfrak{g})$ act on space $\Spin$ by a map $\rho_{\Spin}(A): \Spin \rightarrow \Spin$. We can turn this space into a representation of $\mathfrak{g}$ by taking $A$ to be adjoint action of some $\mathfrak{g}$ element. In other words, an element $x \in \mathfrak{g}$ acts on $\Spin$ by the matrix

\[ \rho_{\Spin(\ad)} (x) = \rho_{\Spin} (\ad (x)) \]

It is easy to see that this formula defines a representation of $\mathfrak{g}$ correctly. We denote the representation it defines by $\Spin(\ad(\mathfrak{g}))$. Clearly, an analogous formula can be applied to any $so(\mathfrak{g})$ representation. For tensor--sector representations (e.g. $\ydiagram{2}_{so(\mathfrak{g})}$ ), such formulas reproduce the usual ``adjoint descendants'' representations from universality theory (e.g. $ Y_2 \oplus Y_2' \oplus Y_2''$). But this formula behaves properly for spinor--sector representations as well.

To get our hands on $\rho_{\Spin}$ maps, we employ the so--called \textit{Cartan's construction}\cite{Cartan1} of spinor representations. It is briefly sketched below for reader's convenience.

 \subsection{Reference material: Cartan's construction for spinors}

 Cartan's construction is a definition of spinor representation $\Spin(V)$ of an orthogonal algebra $so(V)$ that is related to the fundamental inner product space $V$ in seemingly the most direct fashion available. To apply this construction, one first needs to present this space in one of the following forms:
 \[ V = W \oplus W^*\]
 or
 \[ V  = W \oplus W^* \oplus \langle u \rangle\]
 Here $W$ and $W^*$ are two isotropic subspaces, $g\left|_{W} \right. = 0$, $g\left|_{W^*} \right. = 0$, $u \in V$ is a unit--length vector. The metric $g$ defined on $V$ acts like a pairing between $W$ and $W^*$, $W \otimes W^* \rightarrow \mathbb{C}$, and turns them into dual spaces. A possible way to come up with such decompositions is to reduce a given metric $g$ to a sum of squares:
 \[ g(v,v) = v_1^2 + v_2^2 + \ldots + v_n^2\]
 and apply the formula $v_{2a-1}^2 + v_{2a}^2 = (v_{2a - 1} + i v_{2a})(v_{2a - 1} - i v_{2a})$ $\lfloor\frac{\dim V}{2}\rfloor$ times. Then take
 \[\begin{aligned}
 W = \mathrm{span} \left\{ \frac{e_1 + i e_2}{2}, \frac{e_3 + i e_4}{2}, \ldots, \frac{e_{2k -1} + i e_{2k}}{2}\right\}\\
 W^* = \mathrm{span} \left\{ \frac{e_1 - i e_2}{2}, \frac{e_3 - i e_4}{2}, \ldots, \frac{e_{2k -1} - i e_{2k}}{2}\right\}
 \end{aligned}\]
 Just by the look of these formulas we see that even--dimensional inner product spaces $V$ are of the form $W \oplus W^*$, while odd--dimensional ones are of the form $W \oplus W^* \oplus \langle u \rangle$. In the last case, we can take $u = e_n$.

 The spinor representation $\Spin$ is then defined as the exterior algebra of isotropic subspace $\bigwedge{}^{\bullet} W$ endowed with an action of $so(V)$ in some tricky way. To define this action of $so(V)$, we need to introduce \textit{gamma--matrices} first. This is a special name for a tensor in $V \otimes \Spin \otimes \Spin^*$ $\Gamma_{\mu\beta}^{\alpha}$, that is commonly understood as giving a way, for a vector $v \in V$ to act on spinor space $\bigwedge{}^\bullet W$ with a matrix $v^\mu \Gamma^{\alpha}_{\mu\beta}$. Given a decomposition $V = W \oplus W^* (\oplus \langle u \rangle^?)$\footnote{In this subsection, the notation $x^{?}$ is understood to mean that the object $x$ is optional, and exists for odd--dimensional $V$ only.}, such action is readily described:
 \begin{itemize}
 \item Any vector $w \in W$ acts on $\bigwedge{}^{\bullet} W$ by exterior multiplication:
   \[ (w \Gamma): w_i \wedge w_j \wedge \ldots \wedge w_k \mapsto w \wedge w_i \wedge w_j \wedge \ldots \wedge w_k \]
 \item Any vector $\omega \in W^*$ acts on $\bigwedge{}^{\bullet} W$ by contraction (also known as interior product):
   \[ (\omega \Gamma): w_{i_1} \wedge w_{i_2} \wedge \ldots \wedge w_{i_k} \mapsto \sum\limits_{a=1}^{k} (-1)^a \omega(w_{i_k}) w_{i_1} \wedge w_{i_2} \wedge \ldots \wedge \bcancel{w_{i_a}} \wedge \ldots \wedge w_{i_k}\]
   Here we identify the contraction $\omega(w)$ with inner product $g(\omega,w)$ by construction.
 \item The vector $u$, if it is present (i.e. for odd--dimensional $V$), acts by $(-1)^{\deg w}$ on all the homogeneous exterior monomials $w_{i_1} \wedge w_{i_2} \wedge \ldots \wedge w_{i_k}$:
   \[ (u \Gamma): w_{i_1} \wedge w_{i_2} \wedge \ldots \wedge w_{i_k} \mapsto (-1)^k w_{i_1} \wedge w_{i_2} \wedge \ldots \wedge w_{i_k} \]
 \end{itemize}

 If we introduce a basis in $V$ $(e_1, e_2, \ldots, e_k; \epsilon_{k+1}, \epsilon_{k+2}, \ldots, \epsilon_{2k};(u^{?}) )$ that is compatible with $W \oplus W^* (\oplus \langle u \rangle^{?})$ decomposition, we can convert this description into a literal stack of matrices $\Gamma_{1}, \Gamma_{2}, \ldots, \Gamma_{2k}, (\Gamma_{n}^{?})$ pretty mechanically. By taking their linear combinations $v^\mu \Gamma_\mu$ we will then be able to act on $\bigwedge{}^\bullet W$ with arbitrary vectors.

 Now we are ready to define the action of $so(V)$ on $\bigwedge{}^{\bullet} W$. This is done the most conveniently if we identify the elements $\Omega \in so(V)$ with antisymmetric forms having components $\left\{\Omega_{\mu\nu} = g(e_\mu, \Omega e_\nu)\right\}$ for some basis vectors $e_\mu$, $e_\nu$. In terms of $\Omega_{\mu\nu}$ the action is given by the formula:
 
 \[ \rho_{\Spin}(\Omega) = \frac{1}{4} \Omega^{\mu\nu} (\Gamma_\mu \Gamma_\nu - \Gamma_\nu \Gamma_\mu)\]

 (Indices are raised and lowered with the help of metric $g$.) This action turns $\bigwedge{}^{\bullet} W$ into a representation of $so(V)$. It is this representation that bears the name of the \textit{spinor representation} $\Spin(V)$. In particular, this action makes it possible to identify exterior algebras $\bigwedge{}^{\bullet} W$, $\bigwedge{}^{\bullet} W'$ constructed from \textit{different} isotropic subspaces $W$, $W'$. It is straightforward to see from this description that the dimension of $\Spin$ is $2^{\lfloor \frac{\dim V}{2} \rfloor}$.

 For even--dimensional $V$ this representation is reducible: all $\Gamma$--matrices change the parity of an exterior element they act on, and consequently $so(n)$ action preserves this parity. Therefore the subspaces of fixed parity $\bigwedge{}^\text{odd} W$ and $\bigwedge{}^\text{even} W$ are invariant subspaces in $\bigwedge{}^{\bullet} W$. They are called the subspaces of \textit{left and right spinors}. Each of them has dimension $\frac{1}{2} 2^{\lfloor \frac{\dim V}{2} \rfloor}$. For odd--dimensional $V$ the $\Gamma_u$--containing operators $\Omega_{\nu u} \in so(V)$ change parity of exterior products, and indeed $\Spin(V)$ is irreducible in this case.

 A famous informal heuristic claims that ``$\Spin$ is a tensor square root of $\ydiagram{1}$''. By borrowing it, we can claim that we are studying ``a tensor square root of adjoint'' (who wouldn't like to study such a thing?). However, this catchy phrase should be taken with a grain of salt; it is mostly there to mean two things:
 \begin{itemize}
 \item Tensor products of spinor--sector representations are tensor--sector representations. In particular,
   \[ \Spin \otimes \Spin = 1 \oplus \ydiagram{1} \oplus \ydiagram{1,1} \oplus \ldots \oplus \begin{ytableau} \hspace{1pt} \\
     \hspace{1pt} \\
     \raisebox{-2pt}{\vdots} \\
     \hspace{1pt}
   \end{ytableau} \]
   contains the vector representation $V = \ydiagram{1}$ (The height of last column is $\lfloor \frac{\dim(V)}{2} \rfloor$ for odd--dimensional $V$, and $\dim(V)$ for even--dimensional $V$).
 \item Tensor products of spinor--sector and tensor--sector representations are spinor--sector representations.
 \end{itemize}
 Indeed, this behavior mimics integral powers and half--integral powers of multiplicative variables.
 
 We strive to apply this construction to the case $V = \mathfrak{g}$. Now that we know the dimension of $\Spin$, we can write our first $(\alpha,\beta,\gamma)$--formula in this paper:
 \[ \dim \Spin (\ad) =  2^{\lfloor - \frac{(\alpha  + 2 \beta + 2\gamma)(2\alpha + \beta + 2\gamma)(2\alpha + 2\beta + \gamma)}{ 2 \alpha \beta \gamma}\rfloor}n\]
 An honest disclaimer seems to be appropriate here. This formula is one of the \textbf{two} $(\alpha,\beta,\gamma)$--formulas we present. The other one is for the value of quadratic Casimir derived in section~\ref{sec:casimirs}:
 \[ C_2 (\Spin(\ad)) = - \frac{(\alpha+\beta+\gamma)(\alpha+2\beta+2\gamma)(2\alpha+\beta+2\gamma)(2\alpha+2\beta+\gamma)}{\alpha \beta \gamma}\]
 Albeit there is no excessive abundance of universal \textit{formulas} in this paper, we present a number of universal \textit{facts}. These facts concern a peculiar form of decomposition of $\Spin(\ad)$'s into irreducibles. The decompositions are waiting for you right in the next section.

%\newpage 
\section{Computation of $\mathrm{Spin}(\ad)$ for simple Lie algebras}

We start off by presenting the list of answers for irreducible decomposition of spinor--of--adjoint representations of simple Lie algebras.

\begin{center}
\begin{tabular}{|c|c|}
   \hline $sl(n)$ & $2^{\lfloor \frac{n-1}{2}\rfloor} \times \overbrace{\begin{ytableau} \hspace{1pt} & \hspace{1pt} & \none[\dots] & \none[\dots] & \hspace{1pt} \\ \hspace{1pt} & \none[\dots] & \none[\dots] & \hspace{1pt} \\
       \none[\dots] & \none[\dots] & \hspace{1pt} \\ \none[\dots] & \hspace{1pt} \\ \hspace{1pt} \end{ytableau}}^{n-1}$ \\

   \hline $so(n\text{ even})$ & $2^{\lfloor \frac{n}{4}\rfloor} \times \overbrace{\begin{ytableau} \hspace{1pt} & \none[\dots] & \none[\dots] & \hspace{1pt} \\
       \none[\dots] & \none[\dots] & \hspace{1pt} \\ \none[\dots] & \hspace{1pt} \\ \hspace{1pt} \end{ytableau}}^{n/2}$ \\

   \hline $so(n\text{ odd})$ & $ 2^{\lfloor \frac{n}{4}\rfloor} \times \overbrace{\begin{ytableau} \hspace{1pt} & \none[\dots] & \none[\dots] & \hspace{1pt} & \none[\halfbox] \\
       \none[\dots] & \none[\dots] & \hspace{1pt} & \none[\halfbox]  \\ \none[\dots] & \hspace{1pt} & \none[\halfbox] \\ \hspace{1pt} & \none[\halfbox] \\ \none[\halfbox] \end{ytableau}}^{\lfloor n/2 \rfloor} $ \\

   \hline $sp(2n)$ & $2^{\lfloor \frac{n}{2}\rfloor} \times \overbrace{\begin{ytableau} \hspace{1pt} & \hspace{1pt} & \none[\dots] & \none[\dots] & \hspace{1pt} \\ \hspace{1pt} & \none[\dots] & \none[\dots] & \hspace{1pt} \\
       \none[\dots] & \none[\dots] & \hspace{1pt} \\ \none[\dots] & \hspace{1pt} \\ \hspace{1pt} \end{ytableau}}^{n}$ \\

   \hline $\mathfrak{g}_2$ & $ 2\times (1,1)$ \\

   \hline $\mathfrak{f}_4$ & $2^{2} \times (1,1,1,1)$ \\

   \hline $\mathfrak{e}_6$ & $2^3 \times (1,1,1,1,1,1)$ \\

   \hline $\mathfrak{e}_7$ & $2^3 \times (1,1,1,1,1,1,1)$ \\

   \hline $\mathfrak{e}_8$ & $2^4 \times (1,1,1,1,1,1,1,1)$ \\

   \hline
\end{tabular}
\end{center}

Comments on the table:

\begin{itemize}
\item for $sl(n)$ the obtained representation is the direct sum of $2^{\lfloor \frac{n-1}{2}\rfloor}$ copies of the largest ``ladder representation'' there is; that is, of the representation encoded by a Young diagram in the shape of ladder with $n-1$ steps. This general pattern repeats for every simple Lie algebra: every time, $\Spin (\ad)$ turns out to be a discrete sum of $2^{a}$ copies of a single irreducible representation.
\item Moreover, the description of this irreducible summand as ``the largest ladder possible'' seems to be applicable to every algebra where Young--like classification of representations is available. This way, the description of $so(2n)$ and $sp(2n)$ $\Spin(\ad)$ irreducible summands are also matched: these summands are classified by ladder--shaped Young diagram of maximal height, but this maximal height turns out to be $\frac{\dim(\text{defining representation})}{2}$ because dual representations (in tensor sector) are isomorphic for these algebras.
\item For $so(2n+1)$ it turns out that the irreducible summand of $\Spin(\ad)$ belongs not only to the spinorial sector of $so(\ad) = so(\frac{(2n+1)\times 2n}{2})$ (which is by construction), but also to the spinorial sector of $so(2n+1)$ itself; that is, it is a two--valued representation of the corresponding rotation group. Consequently, we suffer from the lack of a standardized Young diagram notation for such a class of representations, and took the liberty to draw the diagrams with ``half--boxes'', following the semi--integer partition notation of the classics such as \cite{Littlewood}. The corresponding representation, $[n+\frac{1}{2}, n - 1 + \frac{1}{2}, n - 2 + \frac{1}{2}, \ldots, \frac{3}{2}, \frac{1}{2}]$, is defined the most easily as the highest--dimensional irreducible subrepresentation of a tensor product $\Spin_{2n+1} \otimes [n,n-1,\ldots,1]$ of the base $\Spin$ representation of $so(2n+1)$, which is irreducible for odd dimensions, and the tensorial ladder representation.
\item For exceptional algebras the irreducible summands are specified in terms of highest weights, which are in turn decomposed in the basis of fundamental weights. The calculation of the characters for exceptional algebras was handled by the software system LiE\cite{LiE}.

\end{itemize}

Now we turn to a sketch of calculations leading to above--tabulated results. Following the standardest of methodologies in representation theory we identify the representations of interest by computing their characters. This allows us to restrict our attention to the action of Cartan subalgebras of corresponding algebras. But for every map of semi--simple Lie algebras $\mathfrak{g} \rightarrow \mathfrak{f}$, including $\ad: \mathfrak{g} \rightarrow so(\mathfrak{g})$ there is a Cartan subalgebra in $\mathfrak{f}$ containing the image of a given Cartan subalgebra in $\mathfrak{g}$. We will see that the matrix representation is particularly useful for the purpose of picking such a subalgebra. The calculation chain will be described for every classical Lie algebra series individually.

\subsection{$sl(n)$}

We would like to introduce a Cartan subalgebra in the space of infinitesimal orthogonal transformations of the space of traceless $n\times n$ matrices. The Killing metric to be preserved has the familiar shape:

\[ \kappa g(X,X) = \sum\limits_{i=1}^{n-1} X_{ii}^2 + (\sum\limits_{i=1}^{n-1} X_{ii})^2 + \sum\limits_{i \neq j} X_{ij} X_{ji}\]

Notice that this metric is already almost cast into the isotropic--coisotropic shape appearing in the definition of spinor space. Catching on that, we introduce some basis elements $H_{ij}$, $1 \leqslant i < j \leqslant n$ in the corresponding orthogonal algebra. They are specified by their action on matrix elements $X_{ij}$:
\[ H_{ij}: X_{ij} \mapsto X_{ij},\ X_{ji} \mapsto -X_{ji},\ X_{pq} \mapsto 0 \text{ if } {p,q} \neq {i,j} \text{ (unordered pair)} \]
These elements are readily seen to commute and can therefore be included into a basis of some Cartan subalgebra. To complete this commutative subalgebra to a maximal one (i.e. Cartan), we also introduce $\lfloor\frac{n-1}{2}\rfloor$ elements $H_i$ having the property $X_{ij} \mapsto 0$ if $i \neq j$; that is, the Cartan subalgebra acting on a subspace consisting of diagonal matrices. The precise shape of $H_i$ will momentarily be seen not to be of importance.

Introduce Cartan generators of $sl(n)$ as $h_i = \mathrm{diag}(0,\ldots,1_{i},-1_{i+1},\ldots,0)$, $i=1,\ldots,n-1$. By comparing their action on $X_{ij}$ we can decompose $\ad(h_i)$ in terms of $H_{ij}$:

 \[ h_i \mapsto \ad(h_i) = - \sum\limits_{j = 1}^{i-1} H_{ji} + \sum\limits_{i+1}^{n} H_{ij} + \sum\limits_{j=1}^{i} H_{j(i+1)} - \sum\limits_{j=i+2}^{n} H_{(i+1)j} \]

 The following diagram\footnote{Deciphering: the asterisks $\mathbf{\ast}$ are put in $ii$ and $i+1,i+1$--cells, where nonzero elements of $h_i$ are located; other cells $m,n$ are marked with eigenvalues $\lambda_{mn}$ $h_i$ acts on $X_{mn}$ with, $[h_i,X_{mn}] = \lambda_{mn} X_{mn}$ if $\lambda_{mn} \neq 0$, and are left unmarked otherwise} depicting eigenvalues with which $[h_{i},\bullet]$ acts on different matrix elements illustrates this formula nicely:

  \[ \begin{pmatrix}
    \hspace{1pt} & \hspace{1pt} & -1 & 1 & \hspace{1pt} & \hspace{1pt}\\
    \hspace{1pt} & \hspace{1pt} & -1 & 1 & \hspace{1pt} & \hspace{1pt}\\
    1 & 1 & \mathbf{\ast} & 2 & 1 & 1\\
    -1 & -1 & -2 & -\mathbf{\ast} & -1 & -1\\
    \hspace{1pt} & \hspace{1pt} & -1 & 1 & \hspace{1pt} & \hspace{1pt}\\
        \hspace{1pt} & \hspace{1pt} & -1 & 1 & \hspace{1pt} & \hspace{1pt}\\
  \end{pmatrix}\]

  Now, using the definition of spinor representation it is easy to see that every Cartan operator of \textit{orthogonal} algebra acts on it with $+$ or $-$ half the eigenvalue of this operator in the defining representation, and every combination of $+$'s and $-$'s for different operators is present exactly once. Put differently, the $2^{\dim \mathfrak{h}_{orth}}$ common eigenvectors of Cartan operators with eigenvalue tuples
  \[\begin{aligned}
  \left(+\frac{1}{2},+\frac{1}{2},+\frac{1}{2},\ldots,+\frac{1}{2},+\frac{1}{2}\right),\\
  \left(+\frac{1}{2},+\frac{1}{2},+\frac{1}{2},\ldots,+\frac{1}{2},-\frac{1}{2}\right),\\
  \left(+\frac{1}{2},+\frac{1}{2},+\frac{1}{2},\ldots,-\frac{1}{2},+\frac{1}{2}\right),\\
  \left(+\frac{1}{2},+\frac{1}{2},+\frac{1}{2},\ldots,-\frac{1}{2},-\frac{1}{2}\right),\\
  \ldots\hspace{1.9cm} \\
  \left(-\frac{1}{2},-\frac{1}{2},-\frac{1}{2},\ldots,-\frac{1}{2},+\frac{1}{2}\right),\\
  \left(-\frac{1}{2},-\frac{1}{2},-\frac{1}{2},\ldots,-\frac{1}{2},-\frac{1}{2}\right),\\
  \end{aligned}\]
  form a basis for the spinor space. This allows us to express a trace over this space as a sum over signs of $H_{ij}$ and $H_k$ eigenvalues:

  \[ \chi_{\Spin(\ad)} = \mathrm{Tr}_{\Spin(\ad)} e^{\sum\limits_i \phi_i h_i} = \sum\limits_{\begin{smallmatrix} \sigma_{ij} = \pm 1;\\ \sigma_{i} = \pm 1\end{smallmatrix}} \exp \left\{ \sum\limits_i \frac{\phi_i}{2} \left( - \sum\limits_{j = 1}^{i-1} \sigma_{ji} + \sum\limits_{i+1}^{n} \sigma_{ij} + \sum\limits_{j=1}^{i} \sigma_{j(i+1)} - \sum\limits_{j=i+2}^{n} \sigma_{(i+1)j} \right)\right\} \]

  Clearly, the terms being summed do not depend on $\sigma_i$'s (that's the principal reason the particular form of $H_i$'s is irrelevant). Therefore the summation over them only brings an extra factor of $2^{\lfloor\frac{n-1}{2}\rfloor}$. As for the rest of formula, let us regroup the exponentials around $\sigma_{ij}$'s:

  \[ \chi_{\Spin(\ad)} = 2^{\lfloor\frac{n-1}{2}\rfloor} \sum\limits_{\sigma_{ij} = \pm 1} \exp \left\{ \sum\limits_{j>i} \sigma_{ij} (\frac{\phi_{i}}{2} - \frac{\phi_{i-1}}{2} - \frac{\phi_j}{2} + \frac{\phi_{j-1}}{2}) \right\} \]

  Hence every term in this summation is a product of exponentials each of which depends only on one $\sigma_{ij}$. Because of that, we can rewrite the whole sum as a product:

  \[\begin{aligned}
  \chi_{\Spin(\ad)} = 2^{\lfloor\frac{n-1}{2}\rfloor} \sum\limits_{\sigma_{ij} = \pm 1} \prod\limits_{j > i}\exp \left\{ \sigma_{ij} (\frac{\phi_{i}}{2} - \frac{\phi_{i-1}}{2} - \frac{\phi_j}{2} + \frac{\phi_{j-1}}{2}) \right\} \\
  =2^{\lfloor\frac{n-1}{2}\rfloor} \prod\limits_{j > i} \sum\limits_{\sigma_{ij} = \pm 1}  \exp \left\{ \sigma_{ij} (\frac{\phi_{i}}{2} - \frac{\phi_{i-1}}{2} - \frac{\phi_j}{2} + \frac{\phi_{j-1}}{2}) \right\} \\
  = 2^{\lfloor\frac{n-1}{2}\rfloor} \prod\limits_{j>i} \left( \exp(\frac{\phi_{i}}{2} - \frac{\phi_{i-1}}{2} - \frac{\phi_j}{2} + \frac{\phi_{j-1}}{2}) + \exp(- \frac{\phi_{i}}{2} + \frac{\phi_{i-1}}{2} + \frac{\phi_j}{2} - \frac{\phi_{j-1}}{2})\right)
  \end{aligned}\]

  Now use conversion formulas:
  \[\begin{aligned}
  x_1 = e^{\phi_1}\\
  x_1 x_2 = e^{\phi_2} \\
  x_1 x_2 x_3 = e^{\phi_3} \\
  \ldots \\
  x_1 \ldots x_{n-1} = e^{\phi_n}\\
  x_1 \ldots x_{n-1} x_n = 1
  \end{aligned}\]
  to rewrite this expression in terms of fundamental eigenvalues $x_i$. We obtain:
  \begin{tcolorbox}[colback=white]
    \[ \chi_{\Spin(\ad)} = 2^{\lfloor\frac{n-1}{2}\rfloor} \prod\limits_{j>i} \left( \sqrt{\frac{x_i}{x_j}} + \sqrt{\frac{x_j}{x_i}} \right)\]
  \end{tcolorbox}
  This expression contains square roots, but it turns out the whole expression is rational, so they all ``cancel out'' by repeated application of the rule $\sqrt{x_i} \sqrt{x_i} = x_i$:
  \[  \chi_{\Spin(\ad)} = 2^{\lfloor\frac{n-1}{2}\rfloor} \prod\limits_{j>i} \frac{x_i + x_j}{\sqrt{x_i x_j}} =  2^{\lfloor\frac{n-1}{2}\rfloor} \frac{\prod\limits_{j>i} (x_i + x_j) }{(\sqrt{x_1 \ldots x_n})^{n-1}} = 2^{\lfloor\frac{n-1}{2}\rfloor} \prod\limits_{j>i} (x_i + x_j) \]
  because of restriction to $sl(n)$. Now if we rewrite the remaining product in terms of Vandermonde's determinants:
  
  \[ \chi_{\Spin(\ad)} = 2^{\lfloor\frac{n-1}{2}\rfloor} \prod\limits_{j>i} \frac{x_i^2 - x_j^2}{x_i - x_j} = 2^{\lfloor\frac{n-1}{2}\rfloor} \frac{\det\limits_{i, k+1 = 1, \ldots n} x_i^{2 k}}{\det\limits_{i, k+1 = 1, \ldots n} x_i^{k}} \]
  
  then in the right--hand side we recognize the bialternant formula of a Schur polynomial corresponding to a partition $[n-1; n-2; \ldots; 3; 2; 1]$. For other simple algebras the role of Vandermonde's determinant ratio is played by the character formula due to Weyl.
  
  \subsection{$so(n)$}

  The analysis of $\Spin(\ad)$ representation of the $so(n)$ series goes quite differently for $n=2k$ and $n=2k+1$ cases. To perform it, we implement $so(n)$ as an algebra of antisymmetric $n \times n$ matrices and break these matrices down into $2 \times 2$ cells:

  \[\left(\begin{array}{cc|cc|c|cc|c}
    0 & x_{12} & x_{13} & x_{14} & \ldots & x_{1,2k-1} & x_{1,2k} & x_{1,n} \\
    -x_{12} & 0 & x_{23} & x_{24} & \ldots & x_{2,2k-1} & x_{2,2k} & x_{2,n} \\ \hline 
    -x_{13} &  -x_{23} & 0 & x_{34}& \ldots & x_{3,2k-1} & x_{3,2k} & x_{3,n} \\
    -x_{14} &  -x_{24} & -x_{34}& 0& \ldots & x_{4,2k-1}& x_{4,2k} & x_{4,n}\\ \hline 
    \vdots  & \vdots  & \vdots & \vdots & \ddots & \vdots & \vdots & \vdots \\ \hline
    -x_{1,2k-1} & -x_{2,2k-1} & x_{3,2k-1} & x_{4,2k-1} & \ldots & 0& x_{2k-1,2k}& x_{2k-1,n} \\
    -x_{1,2k} & -x_{2,2k} & x_{3,2k} & x_{4,2k} & \ldots & -x_{2k-1,2k} & 0 & x_{2k,n}\\ \hline
    -x_{1,n} & -x_{2,n} & x_{3,n} & x_{4,n} & \ldots& -x_{2k-1,n}& -x_{2k,n} & 0 \\
  \end{array}\right)\]

  The last column (and, correspondingly, the last row) of ``half--blocks'' is optional in the sense that it is present for $n=2k+1$ case only. Now the general plan asks us to introduce a Cartan subalgebra in $so(\frac{n(n-1)}{2})$ algebra acting on this matrix space. In terms of matrix elements $x_{ij} = - x_{ji}$ the Killing metric to be preserved by this algebra has the form (up to sign and scale) $\sum\limits_{i, j} x_{ij}^2 $, that is, it coincides with the metric on orthogonal direct sum of Euclidean $\mathbb{C}^4$, $\mathbb{C}^2$ and $\mathbb{C}^1$ spaces (four dimensions per $2 \times 2$ above--diagonal cell, two dimensions for above--diagonal half--blocks, and one dimension per a diagonal cell). We are going to choose Cartan subalgebra in a way compatible with this direct sum picture. For every above--diagonal cell, the same $\mathbb{C}^4$ direct summand can alternatively be spanned by four matrices

  \[ X^{(1)}_{ij} = \begin{pmatrix} 1_{2i-1,2j-1} & -1_{2i-1,2j} \\ -1_{2i,2j-1} & -1_{2i,2j} \end{pmatrix},\ X^{(2)}_{ij} = \begin{pmatrix} 1 & 1 \\ 1 & -1 \end{pmatrix},\ X^{(3)}_{ij} =  \begin{pmatrix} 1 & -1 \\ 1 & 1 \end{pmatrix},\ X^{(4)}_{ij} = \begin{pmatrix} 1 & 1 \\ -1 & 1 \end{pmatrix} \]

 A direct calculation shows they form an orthogonal basis for this space. We pick two Cartan operators per cell: $H^{+}_{ij}$ acts by an infinitesimal rotation in $X_{ij}^{(1)}$, $X_{ij}^{(2)}$--plane and $H^{-}_{ij}$ corresponds to a rotation in $X_{ij}^{(3)}$, $X^{(4)}_{ij}$--plane. Next, if $n$ is odd, then additional ``half--blocks'' are present at the border of the matrix. Each half--block makes a contribution of

  \[ x_{2i-1,n}^2 + x_{2i,n}^2 \]

  into Killing metric, so we introduce a Cartan generator $H_i^{last}$ corresponding to a rotation in $X_{2i-1,n}, X_{2i,n}$--plane. Finally, on top of that there are $\lfloor \frac{n}{4} \rfloor$ Cartan operators acting in the orthogonal complement of space spanned by $X_{ij}$'s, i.e. in the span of diagonal cells. The precise shape of these operators will momentarily be seen to possess no relevance for current inquiries.

  Adjoint action of $SO(n)$ Cartans, picked as diagonal cells enumerated top--left to bottom--right, has the form

  \[ [h_i,X^{(1)}_{ij}] = X^{(2)}_{ij};\ [h_j,X^{(1)}_{ij}] = - X^{(2)}_{ij};\ [h_\text{others}, X^{(1)}_{ij}] = 0\]

    \[ [h_i,X^{(2)}_{ij}] = - X^{(1)}_{ij};\ [h_j,X^{(2)}_{ij}] = X^{(1)}_{ij};\ [h_\text{others}, X^{(1)}_{ij}] = 0\]

      \[ [h_i,X^{(3)}_{ij}] = X^{(4)}_{ij};\ [h_j,X^{(3)}_{ij}] = - X^{(4)}_{ij};\ [h_\text{others}, X^{(1)}_{ij}] = 0\]

      \[ [h_i,X^{(4)}_{ij}] = - X^{(3)}_{ij};\ [h_j,X^{(4)}_{ij}] = X^{(3)}_{ij};\ [h_\text{others}, X^{(1)}_{ij}] = 0\]

      \[ [h_i,X_{2i-1,n}] = -X_{2i,n};\ [h_i,X_{2i,n}] = X_{2i-1,n};\ [h_\text{others}, X_{i,n}] = 0\]
      
  By matching these with $H^{(1)}_{ij}$, $H^{(2)}_{ij}$ we obtain decomposition formulas:

  \[ h_{i} \mapsto \ad(h_i) = \sum\limits_{k > i} (H^{+}_{ik} + H^{-}_{ik}) + \sum\limits_{k<i} (H^{+}_{ki} - H^{-}_{ki})\ \text{(even $n$)}\]

  \[ h_{i} \mapsto \ad(h_i) = \sum\limits_{k > i} (H^{+}_{ik} + H^{-}_{ik}) + \sum\limits_{k<i} (H^{+}_{ki} - H^{-}_{ki}) + H^{last}_i\ \text{(odd $n$)}\]

  With the aid of these formulas we settle for calculating $\mathrm{tr} \left(\sum\limits_{i} \phi_i h_{i} \right)$. The key observation for this calculation is that every $H^{\pm}_{ik}$, as well as unspecified $\lfloor \frac{n}{4} \rfloor$ operators and $H_i^{last}$, if these are present (i.e. for odd $n$) can act with $\pm \frac{1}{2}$ eigenvalues on $\Spin(\ad)$, and every combination of ``$+$'' and ``$-$'' sign occurs exactly once. This is a purely $\mathrm{so}(\ad)$ property, and as such can be checked from the definition of $\Spin$. Now the character at question is

  \[ \chi_{\Spin(\ad)} = \sum\limits_{\begin{smallmatrix}\sigma{ij} = \pm 1;\\ \sigma_{i} = \pm 1\end{smallmatrix}} \exp \left\{ \frac{\phi_i}{2} \sum\limits_{k > i} (\sigma^{+}_{ik} + \sigma^{-}_{ik}) + \frac{\phi_i}{2}\sum\limits_{k<i} (\sigma^{+}_{ki} - \sigma^{-}_{ki}) \right\}\ \text{(even $n$)}\]
  
  \[ \chi_{\Spin(\ad)} = \sum\limits_{\begin{smallmatrix}\sigma_{ij} = \pm 1;\\ \sigma_{i} = \pm 1;\\ \sigma_i^{last} = \pm 1\end{smallmatrix}}\exp \left\{ \sum\limits_{i} \left(\frac{\phi_i}{2} \sum\limits_{k > i} (\sigma^{+}_{ik} + \sigma^{-}_{ik}) + \sum\limits_{k<i} (\sigma^{+}_{ki} - \sigma^{-}_{ki}) + \sigma^{last}_i \right) \right\}\ \text{(odd $n$)}\]

  We readily observe that the quantity being summed does not depend on $\sigma_i$'s; therefore the sum over these variables is merely a sum of constants. Therefore they contribute only multiplicities to the characters; and as there are $\lfloor\frac{n}{4}\rfloor$ $\sigma_i$ variables each taking $+$ and $-$ values independently, these multiplicities are $2^{\lfloor\frac{n}{4}\rfloor}$.

  To deal with $\sigma^{\pm}_{ij}$/$\sigma^{last}$ summation, notice that the expression under sum sign is multiplicative in these variables; namely, by regrouping terms under exponentials around $\sigma_{ij}$ we arrive at sums of expressions

  \[ \exp \left\{ \frac{\sigma^{+}_{ij}}{2} (\phi_i + \phi_j)  + \frac{\sigma^{-}_{ij}}{2} (\phi_i - \phi_j)\right\}\ \text{(even $n$)}\]

  \[ \exp \left\{ \frac{\sigma^{+}_{ij}}{2} (\phi_i + \phi_j)  + \frac{\sigma^{-}_{ij}}{2} (\phi_i - \phi_j) + \frac{\sigma^{last}_i}{2} \phi_i \right\}\ \text{(odd $n$)} \]

and therefore we replace these sums with products

  \[ \chi_{\Spin(\ad)} = 2^{\lfloor\frac{n}{4}\rfloor}\prod\limits_{j>i} \left(e^{\frac{\phi_i + \phi_j}{2}} + e^{- \frac{\phi_i + \phi_j}{2}}\right) \prod\limits_{j>i} \left(e^{\frac{\phi_i - \phi_j}{2}} + e^{\frac{\phi_j - \phi_i}{2}}\right)\ \text{(even $n$)}\]
  
  \[ \chi_{\Spin(\ad)} = 2^{\lfloor\frac{n}{4}\rfloor}\prod\limits_{j>i} \left(e^{\frac{\phi_i + \phi_j}{2}} + e^{- \frac{\phi_i + \phi_j}{2}}\right) \prod\limits_{j>i} \left(e^{\frac{\phi_i - \phi_j}{2}} + e^{\frac{\phi_j - \phi_i}{2}}\right) \prod\limits_{i} \left(e^{\frac{\phi_i}{2}} + e^{-\frac{\phi_i}{2}}\right)\ \text{(odd $n$)}\]

  (if the brackets are expanded, the ``first--or--second--term'' picking pattern matches the $\sigma_{\bullet}$ sign pattern). Now we would like to express these characters in terms of defining representation eigenvalues of $\exp \{\sum\limits_i \phi_i h_i \}$. With our choice of Cartan generators these eigenvalues are $x_i = e^{\phi_i}$, $i = 1, \ldots, \lfloor \frac{n}{2} \rfloor$, their inverses, and, for odd $n$, the number $1$; therefore the characters of spin--adjoint representation is
  \begin{tcolorbox}[colback=white]
  
    \[ \chi_{\Spin(\ad)} = 2^{\lfloor\frac{n}{4}\rfloor}\prod\limits_{j>i} \left(\sqrt{x_i x_j} + \frac{1}{\sqrt{x_i x_j}}\right) \prod\limits_{j>i} \left(\sqrt{\frac{x_i}{x_j}} + \sqrt{\frac{x_j}{x_i}} \right) = 2^{\lfloor\frac{n}{4}\rfloor}\prod\limits_{j>i} \left(x_i + x_j + \frac{1}{x_i} + \frac{1}{x_j}\right)\ \text{(even $n$)} \]

  \[\begin{aligned}
  \chi_{\Spin(\ad)} = & 2^{\lfloor\frac{n}{4}\rfloor}\prod\limits_{j>i} \left(\sqrt{x_i x_j} + \frac{1}{\sqrt{x_i x_j}}\right) \prod\limits_{j>i} \left(\sqrt{\frac{x_i}{x_j}} + \sqrt{\frac{x_j}{x_i}} \right)\prod\limits_{i} \left(\sqrt{x_i} + \frac{1}{\sqrt{x_i}}\right) = \\
  & 2^{\lfloor\frac{n}{4}\rfloor}\prod\limits_{j>i} \left(x_i + x_j + \frac{1}{x_i} + \frac{1}{x_j}\right)\prod\limits_{i} \left(\sqrt{x_i} + \frac{1}{\sqrt{x_i}}\right)\ \text{(odd $n$)}
  \end{aligned}\]

  \end{tcolorbox}
  Notice that the extra factor $\prod\limits_{i} \left(\sqrt{x_i} + \frac{1}{\sqrt{x_i}}\right)$ present for odd $n$, coming from $\sigma_i^{last}$ summation, is a ready--made character for basic spin representation of $so(2n+1)$. These formulas are to be matched with characters of orthogonal algebra; such a matching reveals

  \[ \chi_{\Spin(\ad)} = 2^{\lfloor\frac{n}{4}\rfloor} \chi_{[n/2; n/2-1; \ldots, 1]}\ \text{(even $n$)}\]

  For odd $n$, as we observe directly from the result of our calculations $\Spin(\ad)$ is a two--valued representation: $\chi_{\Spin(\ad)}$ is not a rational function of $x_i$, as the square roots $\sqrt{x_i}$ don't cancel. By comparing well--known irrep decomposition of $\Spin \otimes [\frac{n-1}{2}, \frac{n-2}{2}, \ldots, 1]$ with the branching rule of $so(2n) \hookrightarrow so(2n+1)$ we see that our $\chi_{\Spin(\ad)}$ expression describes $2^{\lfloor \frac{n}{4} \rfloor}$ multiplicity of the ``top'' representation occurring in $\Spin \otimes [\frac{n-1}{2}, \frac{n-2}{2}, \ldots, 1]$.
  
  \subsection{$sp(n=2k)$}

  Quite unsurprisingly, the analysis of $\Spin(\ad)$ for symplectic algebras goes quite hand--in--hand with the logic that helped us with even $so(n)$ algebras. In particular, we start with breaking $2n \times 2n$ symplectic algebras into $2$ by $2$ blocks:

    \[\left(\begin{array}{cc|cc|c|cc}
    m_{11} & m_{12} & m_{13} & m_{14} & \ldots & m_{1,n-1} & m_{1,n} \\
    m_{21} & m_{22} & m_{23} & m_{24} & \ldots & m_{2,n-1} & m_{2,n} \\ \hline 
    m_{31} &  m_{32} & m_{33} & m_{34}& \ldots & m_{3,n-1} & m_{3,n}  \\
    m_{41} &  m_{42} & m_{43}& m_{44} & \ldots & m_{4,n-1}& m_{4,n} \\ \hline 
    \vdots  & \vdots  & \vdots & \vdots & \ddots & \vdots & \vdots\\ \hline
    m_{n-1,1} & m_{n-1,2} & m_{n-1,3} & m_{n-1,4} & \ldots & m_{n-1,n-1} & m_{n-1,n} \\
    m_{n,1} & m_{n,2} & m_{n,3} & m_{n,4} & \ldots& m_{n,n-1}& m_{n,n} \\
  \end{array}\right)\]

    Symplecticity condition

    \[ M^{T} \mathrm{diag} \left( \begin{pmatrix} 0 & 1 \\ -1 & 0\end{pmatrix}_1, \ldots, \begin{pmatrix} 0 & 1 \\ -1 & 0\end{pmatrix}_k \right)+ \mathrm{diag} \left( \begin{pmatrix} 0 & 1 \\ -1 & 0\end{pmatrix}_1, \ldots, \begin{pmatrix} 0 & 1 \\ -1 & 0\end{pmatrix}_k \right)  M = 0 \]

        relates upper--triangular off--diagonal blocks to lower--triangular ones then:

        \[\begin{pmatrix} m_{2i-1,2j-1} & m_{2i-1, 2j} \\ m_{2i,2j-1} & m_{2i,2j} \end{pmatrix} = \begin{pmatrix} -m_{2j,2i} & m_{2j-1,2i} \\ m_{2j,2i-1} & -m_{2i-1,2j-1}\end{pmatrix} \]

        We parameterize the off--diagonal blocks with parameters $a_{ij}, b_{ij}, c_{ij}, d_{ij}: \begin{pmatrix} m_{2i-1,2j-1} & m_{2i-1, 2j} \\ m_{2i,2j-1} & m_{2i,2j} \end{pmatrix} = \begin{pmatrix} a_{ij} & b_{ij} \\ c_{ij} & d_{ij} \end{pmatrix} $ for $i<j$. For the blocks on diagonal the situation is a little different: the upper and lower elements, which we denote by $y_i$ and $z_i$, are independent, but the diagonal elements should be $x_i $ and $-x_i$. Finally, we denote an $sp(n)$ element (that is, a matrix $M$) with given parameters $x_1,y_1,z_1, \ldots, a_{k-1,k}, b_{k-1,k}, c_{k-1,k}, d_{k-1,k}$ by

      \[ M(x_1,y_1,z_1; x_2, y_2, z_2; \ldots; x_k, y_k, z_k;\ a_{12}, b_{12}, c_{12}, d_{12}; a_{13}, b_{13}, c_{13}, d_{13}; \ldots; a_{k-1,k}, b_{k-1,k}, c_{k-1,k}, d_{k-1,k}) \]
      
      In these parameters the Killing metric is proportional to

  \[ \sum\limits_{i} x_i^2 + \sum\limits_{i} y_i z_i + 2 \sum\limits_{i,j} b_{ij} d_{ij} - 2 \sum\limits_{i,j} a_{ij} d_{ij}\]

  We introduce a Cartan subalgebra in Lie algebra of operators, preserving this metric, in the following way. For each pair of $ij$ and $ji$ off--diagonal blocks denote by $H_{ij}^{\slash}$ and $H_{ij}^{\backslash}$ the operators which act on matrices by change of parameters:
  \[ H_{ij}^{\slash}: M(x_1, y_1, z_1; \ldots ; a_{ij}, b_{ij}, c_{ij}, d_{ij}; \ldots) \mapsto M(0\ldots 0; a_{ij}, 0, 0, - d_{ij}; 0 \ldots 0) \]
  \[ H_{ij}^{\backslash}: M(x_1, y_1, z_1; \ldots; a_{ij}, b_{ij}, c_{ij}, d_{ij}; \ldots) \mapsto M(0\ldots 0; 0, b_{ij}, -c_{ij}, 0; 0 \ldots 0) \]
  For each diagonal block we introduce an operator $H_i$ which acts like
    \[ H_{i}: M(x_1, y_1, z_1; \ldots; x_i, y_i, z_i; \ldots) \mapsto M(0\ldots 0; 0, y_i, -z_i ; 0 \ldots 0) \]
We also have to introduce a set of $\lfloor \frac{n}{2} \rfloor$ operators $H(x)$ which act non--destructively on $x_i$ subspace only, but we shall not need their explicit form.

Now an operator $h_i = \mathrm{diag} ( 0_{2 \times 2}^{1}, 0_{2 \times 2}^{2}, \ldots, \begin{pmatrix} 1 & 0 \\ 0 & -1 \end{pmatrix}^{i}, \ldots, 0^{n}_{2 \times 2} )$ in adjoint representation acts on these parameters like

  \[ M(x_1, \ldots , d_{k-1,k}) \mapsto M(0,\ldots 0; 0, 2 y_i, -2 z_i; \ldots ; -a_{ji}, b_{ji}, -c_{ji}, d_{ji}; \ldots; a_{il}, b_{il}, -c_{il}, -d_{il}; 0, \ldots, 0)\]

  Here, $j$ ranges over all the valid index values smaller then $i$, and $l$ ranges over all the valid index values bigger then $i$. This formula means $\ad(h_i)$ decomposes in the $H^{\slash}_{ij}$, $H^{\backslash}_{ij}$, $H_i$ basis as
  \[ h_i \mapsto \ad(h_i) = \sum\limits_{j>i} (H^{\slash}_{ij} + H^{\backslash}_{ij}) + \sum\limits_{j<i} (H_{ji}^{\slash} - H_{ji}^{\backslash}) + 2 H_i\]
  We are to compute $\chi_{\Spin(\ad)} = \mathrm{Tr} \left\{\sum\limits_{i} \phi_i h_i \right\}$ over the spinor representation of $so(sp(2n))$. The key observation for this computation is that every operator $H_{ij}^{\slash,\backslash},H_i, H(x)$ acts with eigenvalues $\pm \frac{1}{2}$, and every combination of signs occurs exactly once. To observe this, notice that $H_{\bullet}$ are essentially infinitesimal rotations in mutually orthogonal 2--planes. Then the fact they act with $\pm$ halves of fundamental eigenvalues in every possible combination is a purely $so$ property which is easily verifiable by definition. Naturally we label the basis vectors in $\Spin(\ad)_{sp(2n)}$ by sequences of signs $(\sigma_{ij}^{\slash},\sigma^{\backslash}_{ij}, \sigma_{i}, \sigma_x) \in \{+,-\}^{2^{\lfloor \frac{n(2n+1)}{2} \rfloor}}$. In this basis $\chi_{\Spin(\ad)}$ takes the form
  \[ \chi_{\Spin(\ad)} = \sum\limits_{\sigma_{\bullet} \in \pm } \exp \left\{ \phi_i \left[ \sum \limits_{j>i} \left(\frac{\sigma^{\slash}_{ij}}{2} + \frac{\sigma^{\backslash}_{ij}}{2}\right) + \sum \limits_{j>i} \left(\frac{\sigma^{\slash}_{ij}}{2} - \frac{\sigma^{\backslash}_{ij}}{2}\right) + 2\frac{\sigma}{2}_i \right] \right\}\]
  As the expression being summed does not depend on binary variables $\sigma(x)$, the summation over these variables is summation of constants (for every other $\sigma$ fixed). Therefore these variables only bring an overall multiplier of $2^{\lfloor\frac{n}{2}\rfloor}$:
  \[ \chi_{\Spin(\ad)} = 2^{\lfloor\frac{n}{2}\rfloor} \sum\limits_{\sigma_{\bullet} \in \pm } \exp \left\{ \phi_i \left[ \sum \limits_{j>i} \left(\frac{\sigma^{\slash}_{ij}}{2} + \frac{\sigma^{\backslash}_{ij}}{2}\right) + \sum \limits_{j>i} \left(\frac{\sigma^{\slash}_{ij}}{2} - \frac{\sigma^{\backslash}_{ij}}{2}\right) + 2\frac{\sigma}{2}_i \right] \right\}\]
  To perform the summation over the rest of $\sigma_{\bullet}$ we perform the following trick. First of all, reorganize the summation under exponential around $\sigma_i$'s:
  \[ \chi_{\Spin(\ad)} = 2^{\lfloor\frac{n}{2}\rfloor} \sum\limits_{\sigma_{\bullet} \in \pm } \exp \left\{ \sum\limits_{i,j} \sigma^{\slash}_{ij} (\frac{\phi_i}{2} + \frac{\phi_j}{2}) + \sum\limits_{i,j} \sigma_{ij}^{\backslash} (\frac{\phi_i}{2} - \frac{\phi_j}{2}) + \sum\limits_{i} \sigma_i \phi_i \right\} \]
  This expression, being a sum of products (of individual exponentials $e^{\pm \frac{\phi_k}{2}}$) can be equivalently given form of product of sums $(e^{+ \frac{\phi_k}{2}} + e^{- \frac{\phi_k}{2}})$:
  \[ \chi_{\Spin(\ad)} = 2^{\lfloor\frac{n}{2}\rfloor} \prod\limits_{i,j} (e^\frac{\phi_i+\phi_j}{2} + e^{-\frac{\phi_i+\phi_j}{2}}) \prod\limits_{i,j} (e^\frac{\phi_i-\phi_j}{2} + e^{\frac{\phi_j-\phi_i}{2}}) \prod\limits_{i} (e^{\phi_i} + e^{-\phi_i}) \]
  For easier comparison, we would like to cast this expression to one depending on fundamental eigenvalues of $Sp(2n)$. This is no big deal: these fundamental eigenvalues are $x_i = e^\phi_i$ and $\frac{1}{x_i} = e^{-\phi_i}$. We therefore arrive at an expression
  \[  \chi_{\Spin(\ad)} = 2^{\lfloor\frac{n}{2}\rfloor} \prod\limits_{i,j} (\sqrt{x_i x_j} + \frac{1}{\sqrt{x_i x_j}}) (\sqrt{\frac{x_i}{x_j}} + \sqrt{\frac{x_j}{x_i}}) \prod\limits_{i} (x_i + \frac{1}{x_i}) \]
  or in explicitly rational form
  \begin{tcolorbox}[colback=white]
  
    \[  \chi_{\Spin(\ad)} = 2^{\lfloor\frac{n}{2}\rfloor} \prod\limits_{i} (x_i + \frac{1}{x_i}) \prod\limits_{i,j} (x_i + x_j + \frac{1}{x_i} + \frac{1}{x_j}) \]

  \end{tcolorbox}
  Computing symplectic characters by well--known formulas\cite{weyl1946classical}, we find that this expression describes the character of \raisebox{0.3\height}{$\ydiagram{1}$}, \raisebox{0.5\height}{$\ydiagram{2,1}$}, \raisebox{0.7\height}{$\ydiagram{3,2,1}$}, \raisebox{0.9\height}{$\ydiagram{4,3,2,1}$}, etc.

  \subsection{Exceptional algebras}
  
  For exceptional algebras the overall strategy goes along more or less the same lines. The Killing metric has the form
  \[ \sum\limits_{\alpha} e_{\alpha} f_{\alpha} + \sum g_{\alpha\beta} h_\alpha h_\beta\]
  where $e_{\alpha}$, $f_{beta}$ are coordinates dual to roots, $h_{\alpha}$ are coordinates on some Cartan subalgebra. An $so(\mathfrak{g})$ Cartan subalgebra can be generated by operators
  \[ H_{\alpha}: e_\alpha \mapsto e_{\alpha};\ f_{\alpha} \mapsto - f_{\alpha};\ \text{others}\mapsto 0\]
  plus some $\lfloor \frac{rank}{2} \rfloor$ operators $H^{(C)}_{i}$ which act on Cartan subalgebra only. The decomposition of $\ad(h_\alpha)$ in these can be read off the Cartan matrix and the set of positive roots; let us write it in the form $\ad(h_\alpha) = \sum\limits_\beta C_{\alpha \beta} H_\beta$. The $H^{(C)}_i$'s are not involved in these decompositions. We are to compute
  \[ \chi (\Spin(\ad)) = \mathrm{tr} \exp \left( \sum \phi_\alpha h_\alpha \right) \]
  over the $\Spin(\ad)$ space. Each of operators $H_{\alpha}$, $H^{(C)}_i$ acts on this space with eigenvalues of $\pm \frac{1}{2}$; each combination of signs occurs exactly once. We therefore arrive at a sum
  \[ \chi(\Spin(\ad)) = 2^{\lfloor\frac{rk}{2} \rfloor}\sum\limits_{\sigma_{\alpha} \in \pm} \exp \left\{ \sum\limits_{\alpha,\beta} \phi_{\beta} C_{\alpha\beta} \frac{\sigma_{\alpha}}{2} \right\} \]
  where the factor of $2^{\lfloor\frac{rk}{2} \rfloor}$ in this formula comes from ``constant'' summation over $H^{(C)}_i$. The program LiE can compute such sums very well; the answers turn out to be
    
  \[ 2 \chi_{(1,1)}\ \text{(for the case of $\mathfrak{g}_2$)} \]
  \[ 4 \chi_{(1,1,1,1)}\ \text{(for the case of $\mathfrak{f}_4$)} \]
  \[ 8 \chi_{(1,1,1,1,1,1)}\ \text{(for the case of $\mathfrak{e}_6$)}\]

    Here the irreducible representations are labeled by their highest weights, for the lack of better notation. These results make us suspect that for $E_7$ and $E_8$ the characters in questions should be
  \[ 8 \chi_{(1,1,1,1,1,1,1)}\ (\mathfrak{e}_7)\]
  \[ 16 \chi_{(1,1,1,1,1,1,1)}\ (\mathfrak{e}_8)\]
  Although the memory limitations did not allow us to check this explicitly, there is a workaround. From this form of characters, we see that lexicographically lowest terms (in variables $x_\alpha = e^{\phi_\alpha}$) are
  \[ 8 x_1 x_2 x_3 x_4 x_5 x_6 x_7\]
  and
  \[ 16 x_1 x_2 x_3 x_4 x_5 x_6 x_7 x_8\]
  for $E_7$ and $E_8$, respectively. This implies the spinor--of--adjoint representations for these algebras certainly contain $ 8 \times (1,1,1,1,1,1,1)$ and $ 16 \times (1,1,1,1,1,1,1,1) $ as subrepresentations. By finding the dimensions of these representations ($2^{63}$ for $(1,1,1,1,1,1,1)_{E_7}$ and $2^{120}$ for $(1,1,1,1,1,1,1,1)_{E_8}$) instead of full characters, \textbf{we see that they actually \emph{exhaust} spinor--of--adjoints}. Summing up:
  \begin{tcolorbox}[colback=white]
  \[\begin{aligned}
  \Spin(\ad(\mathfrak{g}_2)) = 2 \chi_{(1,1)} \\
  \Spin(\ad(\mathfrak{f}_4)) = 4 \chi_{(1,1,1,1)}\\
  \Spin(\ad(\mathfrak{e}_6)) = 8 \chi_{(1,1,1,1,1,1)}\\
  \Spin(\ad(\mathfrak{e}_7)) = 8 \chi_{(1,1,1,1,1,1,1)}\\
  \Spin(\ad(\mathfrak{e}_8)) = 16 \chi_{(1,1,1,1,1,1,1)}
  \end{aligned}\]
  \end{tcolorbox}
  
  It looks like the vector $\bigwedge\limits_{\alpha=1}^{\rank} e_{\alpha}$ in spinor space, viewed as a total exterior power of $\mathrm{Span}(e_\alpha)$ (which is an isotropic subspace) is a highest--weight vector in this representation, as well as its exterior products with isotropic Cartan elements. This interpretation is not put to test here.
  
  \section{Why is there only one irrep?}
  \label{sec:casimirs}

  A quick glance at the answers reveals the following common (or ``universal'') properties:
  \begin{enumerate}
  \item all $\Spin(\ad)$ representations for simple Lie groups turn out to be multiplicities of a single irreducible representation;
  \item this representation comes, however, with rather large multiplicity --- namely, one of $2^{\lfloor \frac{rank}{2} \rfloor}$.
  \end{enumerate}
  Both these facts admit a general explanation, not relying on specific calculations. In this section we present one for the former property and the next one is dedicated to the latter one.

  For simple Lie algebras to prove a representation is a multiplicity of irreducible is the same thing as to prove all Casimir operators act on it by scalar multiplication. We therefore settle to prove this fact; our presentation, according to the customs of Vogel's theory, is diagrammatic.

  Before we go into the proof we have to develop a form of diagram technique appropriate for spinorial representations. This diagram technique consists of two parts: one comes from the initial Lie algebra, while the other comes from the theory of orthogonal algebra. As the second part is new, we focus on that.

  The principal invariant connecting spin representation of an orthogonal algebra with its defining representation are $\Gamma$--matrices. These are invariant tensors in $\Spin \otimes \overline{\Spin} \otimes \square$. We denote the $\Spin$ representation of $so(\mathfrak{g})$ with a thick dark green line, and $\square$ --- which is in our case an adjoint representation of underlying $\mathfrak{g}$ algebra --- with red line. $\Gamma$--matrices are then three--valent vertices with a red leg, incoming green leg and outcoming green leg:

  \begin{center}
  \begin{asy}
unitsize(0.7pt);
    draw((0,0)--(0,30),red);
    label("$a$",(0,35));
    draw((-30,0)--(30,0),rgb(0.1,0.35,0.1)+linewidth(2));
    draw((0,0)--(30,0),rgb(0.1,0.35,0.1),MidArrow);
    //draw((-30,0)--(30,0),rgb(0.1,0.35,0.1),Arrow);
    label("$\beta$",(-35,0));
    label("$\alpha$",(35,0));
    fill(circle((0,0),3.5),rgb(0.1,0.35,0.1));
    label("$\Gamma_{a \beta}^\alpha$",(0,-1.5),S);
  \end{asy}
  \end{center}

  The main property of $\Gamma$--matrices is the Clifford property. This property reads:
  \[ \Gamma_{a \gamma}^\alpha \Gamma_{b \beta}^\gamma + \Gamma_{b \gamma}^\alpha \Gamma_{a \beta}^\gamma = 2 k_{ab} \delta^\alpha_\beta  \]
  or diagrammatically:

  \begin{center}
  \begin{asy}
unitsize(0.7pt);
    draw((15,0)--(15,30),red);
    draw((-15,0)--(-15,30),red);
    draw((-30,0)--(30,0),rgb(0.1,0.35,0.1)+linewidth(2));
    draw((-15,0)--(15,0),rgb(0.1,0.35,0.1),MidArrow);
    fill(circle((-15,0),3.5),rgb(0.1,0.35,0.1));
    fill(circle((15,0),3.5),rgb(0.1,0.35,0.1));

    label("$+$",(40,15));

    draw((65,0)--(95,30),red);
    draw((95,0)--(65,30),white+linewidth(3));
    draw((95,0)--(65,30),red);
    draw((50,0)--(110,0),rgb(0.1,0.35,0.1)+linewidth(2));
    draw((65,0)--(95,0),rgb(0.1,0.35,0.1),MidArrow);
    fill(circle((65,0),3.5),rgb(0.1,0.35,0.1));
    fill(circle((95,0),3.5),rgb(0.1,0.35,0.1));

    label("$= 2$",(120,15));

    draw(arc((160,30),(145,30),(175,30),CCW),red);
    draw((130,0)--(190,0),rgb(0.1,0.35,0.1)+linewidth(2));
    draw((130,0)--(190,0),rgb(0.1,0.35,0.1),MidArrow);
  \end{asy}
  \end{center}

  This property is standard, and easily verifiable with the help of ``exterior power of isotropic'' definition we use. Another property which has to be checked by definition is specific for odd dimensions; it regards a maximal--degree totally antisymmetric product of $\Gamma$--matrices, i.e. a contraction of $\left(\Gamma_{\mu_1} \Gamma_{\mu_2} \ldots \Gamma_{\mu_{2k +1}}\right)^\alpha_{\beta}$ with Levi--Civita tensor $\epsilon^{\mu_1 \mu_2 \ldots \mu_{2 k+1}}$:
  \[ \epsilon^{\mu_1 \mu_2 \ldots \mu_{2 k+1}} \Gamma^\alpha_{\mu_1 \gamma_1} \Gamma^{\gamma_1}_{\mu_2 \gamma_{2}} \ldots \Gamma^{\gamma_{2k}}_{\mu_{2k +1}\beta} = (2 k + 1)! \delta^{\alpha}_{\beta}\]
  or diagrammatically:
  \begin{center}
    \begin{asy}
      unitsize(0.7pt);
      path levicivita = 20*I--10*I*exp(2*pi*I*0.5/5)--20*I*exp(2*pi*I/5);
      for (int k=1; k<5; k=k+1)
          levicivita = levicivita--20*I*exp(2*pi*I*k/5)--10*I*exp(2*pi*I*(k+0.5)/5)--20*I*exp(2*pi*I*(k+1)/5);

      levicivita = levicivita -- cycle;
      levicivita = shift((0,30))*levicivita;

      path contract = arc((0,0),(0,30),(-30,0));
      for (int k = 2; k>=-2; k = k - 1)
          draw(scale(k,1)*contract,red);
      fill(levicivita,pink);
      draw(levicivita,red+linewidth(2));
      label("$\epsilon$",(0,30));

      for (int k = 2; k>=-2; k = k - 1) {
        fill(circle((-30*k,0),3.5),rgb(0.1,0.35,0.1));
        if (k < 2 && k > -2)
           label("\ldots",(-30*k,-12));
        draw((-30*k,0)--(-30*(k-1),0),rgb(0.1,0.35,0.1),MidArrow);
      }
      draw((-90,0)--(-60,0),rgb(0.1,0.35,0.1),MidArrow);
      label("1",(-60,-12),rgb(0.1,0.35,0.1));
      label("$2k+1$",(70,-12),rgb(0.1,0.35,0.1));

    draw((-90,0)--(90,0),rgb(0.1,0.35,0.1)+linewidth(2));

    label("$ = $",(100,20));

    label("$(2 k + 1)!$",(155,20));
    draw((110,0)--(200,0),rgb(0.1,0.35,0.1)+linewidth(2));
    draw((140,0)--(170,0),rgb(0.1,0.35,0.1),MidArrow);
    
    \end{asy}
  \end{center}
  (for even dimensions, this $\epsilon\Gamma$--contraction is not scalar). Once again, this is purely orthogonal--group property, so it holds even before adjoint reduction.  It can be proven that these two properties generate all the identities involving $\Gamma$--matrices and their products.

  The graphical similarity of $\Gamma$ matrices with the usual action tensors in $\mathrm{Rep} \otimes \overline{\mathrm{Rep}} \otimes \ad$ may lead reader to believe the action of Lie algebra on $\Spin(\ad)$ is defined by them. That would be a mistake. The correct action is defined by composition of adjoint representation:

  \begin{center}
    \begin{asy}
unitsize(0.7pt);
      draw((0,30)--(0,15),red);
      draw(arc((0,0),(-15,0),(15,0),CW),red);
      fill(circle((0,15),2),red);
    \end{asy}
  \end{center}

  with orthogonal group action $\omega_{\mu\nu} \mapsto \frac{1}{2} (\Gamma_{\mu}\Gamma_{\nu} - \Gamma_{\nu}\Gamma_{\mu})$:

    \begin{center}
  \begin{asy}
unitsize(0.7pt);
    draw((15,0)--(15,30),red);
    label("$\nu$",(15,30),N);
    draw((-15,0)--(-15,30),red);
    label("$\mu$",(-15,30),N);
    draw((-30,0)--(30,0),rgb(0.1,0.35,0.1)+linewidth(2));
    draw((-15,0)--(15,0),rgb(0.1,0.35,0.1),MidArrow);
    fill(circle((-15,0),3.5),rgb(0.1,0.35,0.1));
    fill(circle((15,0),3.5),rgb(0.1,0.35,0.1));

    label("$-$",(40,15));

    draw((65,0)--(95,30),red);
    label("$\nu$",(95,30),N);
    draw((95,0)--(65,30),white+linewidth(3));
    draw((95,0)--(65,30),red);
    label("$\mu$",(65,30),N);
    draw((50,0)--(110,0),rgb(0.1,0.35,0.1)+linewidth(2));
    draw((65,0)--(95,0),rgb(0.1,0.35,0.1),MidArrow);
    fill(circle((65,0),3.5),rgb(0.1,0.35,0.1));
    fill(circle((95,0),3.5),rgb(0.1,0.35,0.1));
  \end{asy}
    \end{center}

  and is so given by a ``$f\Gamma\Gamma$--bell'' diagram:

    \begin{center}
    \begin{asy}
unitsize(0.7pt);
      draw((0,30)--(0,15),red);
      draw(arc((0,0),(-15,0),(15,0),CW),red);
      fill(circle((0,15),2),red);
      draw((-30,0)--(30,0),rgb(0.1,0.35,0.1)+linewidth(2));
    draw((-15,0)--(15,0),rgb(0.1,0.35,0.1),MidArrow);
    fill(circle((-15,0),3.5),rgb(0.1,0.35,0.1));
    fill(circle((15,0),3.5),rgb(0.1,0.35,0.1));
    \end{asy}
  \end{center}

    As a teaser of what's about to happen we prove that quadratic Casimir acts on spinor--of--adjoint representation as a scalar, and compute the value of this scalar as promised:
    
    \begin{center}
        \begin{asy}
          unitsize(0.7pt);
          draw(arc((-20,0),(-35,0),(-5,0),CW),red);
          draw(arc((20,0),(35,0),(5,0)),red);
          draw(arc((0,15),(-20,15),(20,15),CW),red);
          draw((-40,0)--(40,0),rgb(0.1,0.35,0.1)+linewidth(2));
          draw((-15,0)--(15,0),rgb(0.1,0.35,0.1),MidArrow);

          label("$=$",(45,15));
          label("IHX",(45,30));

          draw(arc((75,0),(55,0),(95,0),CW),red);
          draw(arc((105,0),(85,0),(125,0),CW),white+linewidth(3));
          draw(arc((105,0),(85,0),(125,0),CW),red);
          draw(arc((90,20),(75,20),(105,20),CW),red);
          draw((50,0)--(130,0),rgb(0.1,0.35,0.1)+linewidth(2));
          draw((75,0)--(105,0),rgb(0.1,0.35,0.1),MidArrow);

          label("$+$",(135,15));

          draw(arc((175,0),(145,0),(205,0),CW),red);
          draw(arc((175,0),(160,0),(190,0),CW),red);
          draw((175,30)--(175,15),red);
          draw((140,0)--(210,0),rgb(0.1,0.35,0.1)+linewidth(2));
          draw((160,0)--(190,0),rgb(0.1,0.35,0.1),MidArrow);

          label("$= 2$",(220,15));
          label("\tiny Clifford",(220,30));

          draw(arc((255,0),(235,0),(275,0),CW),red);
          draw(arc((285,0),(265,0),(305,0),CW),white+linewidth(3));
          draw(arc((285,0),(265,0),(305,0),CW),red);
          draw(arc((270,20),(255,20),(285,20),CW),red);
          draw((230,0)--(310,0),rgb(0.1,0.35,0.1)+linewidth(2));
          draw((255,0)--(285,0),rgb(0.1,0.35,0.1),MidArrow);

          label("$+2$",(320,15));

          draw(arc((355,0),(335,0),(355,20),CW),red);
          draw(arc((385,0),(385,20),(405,0),CW),red);
          draw(circle((370,20),15),red);
          draw((330,0)--(410,0),rgb(0.1,0.35,0.1)+linewidth(2));
          draw((355,0)--(385,0),rgb(0.1,0.35,0.1),MidArrow);

          label("$=$",(415,15));

        \end{asy}
    \end{center}
    
    \begin{center}
      \begin{asy}
        unitsize(0.7pt);
        
          label("$= - 2$",(425,15));
          label("\tiny Clifford",(420,30));

          draw(arc((460,0),(445,0),(475,0),CW),red);
          draw(arc((500,0),(515,0),(485,0)),red);
          draw(arc((480,15),(460,15),(500,15),CW),red);
          draw((440,0)--(520,0),rgb(0.1,0.35,0.1)+linewidth(2));
          draw((465,0)--(495,0),rgb(0.1,0.35,0.1),MidArrow);

          label("$+6$",(530,15));

          draw(arc((565,0),(545,0),(565,20),CW),red);
          draw(arc((595,0),(595,20),(615,0),CW),red);
          draw(circle((580,20),15),red);
          draw((540,0)--(620,0),rgb(0.1,0.35,0.1)+linewidth(2));
          draw((565,0)--(595,0),rgb(0.1,0.35,0.1),MidArrow);

          label("$=2$",(630,15));

          draw(arc((665,0),(645,0),(665,20),CW),red);
          draw(arc((695,0),(695,20),(715,0),CW),red);
          draw(circle((680,20),15),red);
          draw((640,0)--(720,0),rgb(0.1,0.35,0.1)+linewidth(2));
          draw((665,0)--(695,0),rgb(0.1,0.35,0.1),MidArrow);
          
        \end{asy}
    \end{center}

    But by symmetry of diagrams and Clifford's relations,
    
  \begin{center}
    \begin{asy}
      unitsize(0.7pt);
      
      draw(arc((-15,0),(-35,0),(-15,20),CW),red);
      draw(arc((15,0),(15,20),(35,0),CW),red);
      draw(circle((0,20),15),red);
      draw((-40,0)--(40,0),rgb(0.1,0.35,0.1)+linewidth(2));
      draw((-15,0)--(15,0),rgb(0.1,0.35,0.1),MidArrow);
      
      label("=",(45,15));

      pair a = (95,15+5/sqrt(2));
      draw(shift(a)*((-15,15)+5*exp(5*I*pi/4)--(15,-15)+5*exp(-I*pi/4)),red);
      draw(shift(a)*((15,15)+5*exp(-I*pi/4)--(-15,-15)+5*exp(5*I*pi/4)),white+linewidth(3));
      draw(shift(a)*((15,15)+5*exp(-I*pi/4)--(-15,-15)+5*exp(5*I*pi/4)),red);
      draw(shift(a)*arc((-15,15),(-15,15)+5*exp(5*I*pi/4),(-15,20),CW),red);
      draw(shift(a)*(arc((15,15),(15,20),(15,15)+5*exp(-I*pi/4),CW)),red);
      draw(shift(a)*(circle((0,20),15)),red);
      draw((55,0)--(135,0),rgb(0.1,0.35,0.1)+linewidth(2));
      draw((80,0)--(110,0),rgb(0.1,0.35,0.1),MidArrow);

      label("$= - $",(145,15));

      draw(arc((180,0),(160,0),(180,20),CW),red);
      draw(arc((210,0),(210,20),(230,0),CW),red);
      draw(circle((195,20),15),red);
      draw((155,0)--(235,0),rgb(0.1,0.35,0.1)+linewidth(2));
      draw((180,0)--(210,0),rgb(0.1,0.35,0.1),MidArrow);

      label("$+ 2$",(245,15));

      draw(circle((295,20),15),red);
      draw((280,20)--(310,20),red);
      draw((255,0)--(335,0),rgb(0.1,0.35,0.1)+linewidth(2));
      draw((280,0)--(310,0),rgb(0.1,0.35,0.1),MidArrow);

      label("$=$",(340,15));

      draw(circle((385,20),15),red);
      draw((370,20)--(400,20),red);
      draw((345,0)--(425,0),rgb(0.1,0.35,0.1)+linewidth(2));
      draw((370,0)--(400,0),rgb(0.1,0.35,0.1),MidArrow);
    \end{asy}
  \end{center}

  The $\Theta$--diagram has been calculated long ago \cite{Vogel-universal}; by getting the normalization right, we obtain the formula
  \begin{tcolorbox}[colback=white]
    
      \[ C_2 (\Spin(\ad)) = - \frac{(\alpha+\beta+\gamma)(\alpha+2\beta+2\gamma)(2\alpha+\beta+2\gamma)(2\alpha+2\beta+\gamma)}{\alpha \beta \gamma}\]
 
  \end{tcolorbox}
  We now move on to the general proof. By well--known logic, all Casimir operators of a simple Lie algebra can be expressed as linear combinations of symmetric ones (otherwise, we can replace some product of operators $x_\alpha x_\beta$ with $\frac{1}{2}(x_\alpha x_\beta + x_\beta x_\alpha) + \frac{1}{2} [x_\alpha,x_\beta]$, where the latter term, being an element of a Lie algebra, has a lower degree). Essentially, we contrast the Casimir symmetry with $\Gamma$--matrices (almost) anti--symmetry, expressed by Clifford property. We denote the Casimir element as a big red blob:

  \begin{center}
    \begin{asy}
unitsize(0.7pt);
      draw((-45,60)--(-45,0),red);
      draw((-15,60)--(-15,0),red);
      draw((15,60)--(15,0),red);
      draw((45,60)--(45,0),red);
      fill(ellipse((0,60),50,30),pink);
      draw(ellipse((0,60),50,30),red+linewidth(3));
      label("$C$",(0,60));

      label("$=$",(60,30));

      draw((75,60)--(75,0),red);
      draw((105,30)--(165,0),red);
      draw((135,60)--(135,0),red);
      draw((165,60)--(165,35),red);
      draw(arc((155,35),(165,35),(155,35)+(10-10*I)/sqrt(2),CW),red);
      draw((153,33.5)+(1-I)*sqrt(0.5)*(10,0)--(105,0.5),white+linewidth(3));
      draw((155,35)+(1-I)*sqrt(0.5)*(10,0)--(105,0),red);
      fill(ellipse((120,60),50,30),pink);
      draw(ellipse((120,60),50,30),red+linewidth(3));
      label("$C$",(120,60));
    \end{asy}
  \end{center}

  Of course, it should be an invariant element in symmetric power of adjoint:

  \begin{center}
    \begin{asy}
unitsize(0.7pt);
      void casimir (pair p) {
        draw((p+(-45,60))--(p+(-45,0)),red);
        draw((p+(-15,60))--(p+(-15,0)),red);
        draw((p+(15,60))--(p+(15,0)),red);
        draw((p+(45,60))--(p+(45,0)),red);
        fill(ellipse(p+(0,60),50,30),pink);
        draw(ellipse(p+(0,60),50,30),red+linewidth(3));
        label("$C$",p+(0,60));
      }

      casimir((0,0));
      draw((-40,15)--(55,15),white+linewidth(3));
      draw((-45,15)--(55,15),red);
      
      label("$+$",(60,30));

      casimir((120,0));
      draw((110,15)--(175,15),white+linewidth(3));
      draw((105,15)--(175,15),red);

      label("$+ \ldots +$",(190,30));
      casimir((260,0));
      draw((305,15)--(325,15),red);

      label("$=0$",(350,30));
      
    \end{asy}
  \end{center}
  
  We will also need the invariance property of $\Gamma$--matrices:

  \begin{center}
    \begin{asy}
unitsize(0.7pt);
        draw((-15,45)--(-15,15),red);
      draw(arc((-15,0),(-30,0),(0,0),CW),red);
      draw((15,45)--(15,0),red);
      draw((-40,0)--(25,0),rgb(0.1,0.35,0.1)+linewidth(2));
      draw((-30,0)--(0,0),rgb(0.1,0.35,0.1),MidArrow);
    fill(circle((-30,0),3.5),rgb(0.1,0.35,0.1));
    fill(circle((0,0),3.5),rgb(0.1,0.35,0.1));
    fill(circle((15,0),3.5),rgb(0.1,0.35,0.1));

    label("$-$",(30,15));

      draw(arc((75,0),(60,0),(90,0),CW),red);
      draw((60,45)--(75,15),red);
      draw((45,0)--(90,45),white+linewidth(3));
      draw((45,0)--(90,45),red);
      draw((35,0)--(100,0),rgb(0.1,0.35,0.1)+linewidth(2));
      draw((60,0)--(90,0),rgb(0.1,0.35,0.1),MidArrow);
    fill(circle((45,0),3.5),rgb(0.1,0.35,0.1));
    fill(circle((60,0),3.5),rgb(0.1,0.35,0.1));
    fill(circle((90,0),3.5),rgb(0.1,0.35,0.1));

    label("$- 4$",(105,15));

      draw((135,30)--(135,0),red);
      draw(arc((135,45),(120,45),(150,45)),red);
      draw((110,0)--(160,0),rgb(0.1,0.35,0.1)+linewidth(2));
      draw((110,0)--(140,0),rgb(0.1,0.35,0.1),MidArrow);
      draw((130,0)--(160,0),rgb(0.1,0.35,0.1),MidArrow);
    fill(circle((135,0),3.5),rgb(0.1,0.35,0.1));
    //fill(circle((145,0),3.5),rgb(0.1,0.35,0.1));

    label("$= 0 $",(155,15));
    
    \end{asy}
  \end{center}
  
  which, by the way, follows from Clifford's property:

    \begin{center}
    \begin{asy}
unitsize(0.7pt);
      draw((-15,45)--(-15,15),red);
      draw(arc((-15,0),(-30,0),(0,0),CW),red);
      draw((15,45)--(15,0),red);
      draw((-40,0)--(25,0),rgb(0.1,0.35,0.1)+linewidth(2));
      draw((-30,0)--(0,0),rgb(0.1,0.35,0.1),MidArrow);
      fill(circle((-30,0),3.5),rgb(0.1,0.35,0.1));
      fill(circle((0,0),3.5),rgb(0.1,0.35,0.1));
      fill(circle((15,0),3.5),rgb(0.1,0.35,0.1));

    label("$=-$",(30,15));

    draw((90,45)--(90,30),red);
    draw(arc((75,0),(60,0),(75,15),CW),red);
    draw(arc((75,30),(75,15),(90,30)),red);
    draw(arc((60,0),(45,0),(75,0),CW),white+linewidth(3));
    draw(arc((60,0),(45,0),(75,0),CW),red);
    draw((60,45)--(60,15),red);
    draw((35,0)--(100,0),rgb(0.1,0.35,0.1)+linewidth(2));
    draw((75,0)--(100,0),rgb(0.1,0.35,0.1),MidArrow);
    fill(circle((45,0),3.5),rgb(0.1,0.35,0.1));
    fill(circle((75,0),3.5),rgb(0.1,0.35,0.1));
    fill(circle((60,0),3.5),rgb(0.1,0.35,0.1));

    label("$+2$",(105,15));

    draw((135,45)--(135,15),red);
    draw(arc((135,0),(120,0),(135,15),CW),red);
    draw((135,15)--(150,15),red);
    draw(arc((150,30),(150,15),(165,30)),red);
    draw((165,45)--(165,30),red);
    draw((110,0)--(175,0),rgb(0.1,0.35,0.1)+linewidth(2));
    draw((140,0)--(170,0),rgb(0.1,0.35,0.1),MidArrow);
    fill(circle((120,0),3.5),rgb(0.1,0.35,0.1));

    label("$ = $",(180,15));

    draw(arc((225,45),(240,45),(225,30),CW),red);
    draw(arc((225,0),(195,0),(225,30),CW),red);
    draw(arc((225,0),(210,0),(240,0),CW),red);
    draw((225,45)--(225,20),white+linewidth(3));
    draw((225,45)--(225,15),red);
    draw((185,0)--(250,0),rgb(0.1,0.35,0.1)+linewidth(2));
    draw((210,0)--(240,0),rgb(0.1,0.35,0.1),MidArrow);
    fill(circle((210,0),3.5),rgb(0.1,0.35,0.1));
    fill(circle((240,0),3.5),rgb(0.1,0.35,0.1));
    fill(circle((195,0),3.5),rgb(0.1,0.35,0.1));

    label("$+4$",(255,15));

    draw((285,30)--(285,0),red);
    draw(arc((285,45),(270,45),(300,45)),red);
    draw((260,0)--(310,0),rgb(0.1,0.35,0.1)+linewidth(2));
    draw((260,0)--(290,0),rgb(0.1,0.35,0.1),MidArrow);
    draw((280,0)--(310,0),rgb(0.1,0.35,0.1),MidArrow);
    fill(circle((285,0),3.5),rgb(0.1,0.35,0.1));

    \end{asy}
    \end{center}

  By all said, the action of the Casimir element on $\Spin(\ad)$ is depicted by:

    \begin{center}
    \begin{asy}
unitsize(0.7pt);
      draw((-45,60)--(-45,0),red);
      draw((-15,60)--(-15,0),red);
      draw((15,60)--(15,0),red);
      draw((45,60)--(45,0),red);
      fill(ellipse((0,60),50,30),pink);
      draw(ellipse((0,60),50,30),red+linewidth(3));
      label("$C$",(0,60));
      draw(arc((-45,-10),(-35,-10),(-55,-10)),red);
      draw(arc((-15,-10),(-5,-10),(-25,-10)),red);
      draw(arc((15,-10),(25,-10),(5,-10)),red);
      draw(arc((45,-10),(55,-10),(35,-10)),red);
      draw((-60,-10)--(60,-10),rgb(0.1,0.35,0.1)+linewidth(2));
      draw((-15,-10)--(15,-10),rgb(0.1,0.35,0.1),MidArrow);
      
    \end{asy}
    \end{center}
  
  Apply the invariance property to, say, the first leg. Obtain

    \begin{center}
    \begin{asy}
unitsize(0.7pt);
      draw((-45,60)--(-45,0),red);
      draw((-15,60)--(-15,0),red);
      draw((15,60)--(15,0),red);
      draw((45,60)--(45,0),red);
      fill(ellipse((0,60),50,30),pink);
      draw(ellipse((0,60),50,30),red+linewidth(3));
      label("$C$",(0,60));
      draw(arc((-45,-10),(-35,-10),(-55,-10)),red);
      draw(arc((-15,-10),(-5,-10),(-25,-10)),red);
      draw(arc((15,-10),(25,-10),(5,-10)),red);
      draw(arc((45,-10),(55,-10),(35,-10)),red);
      draw((-60,-10)--(60,-10),rgb(0.1,0.35,0.1)+linewidth(2));
      draw((-15,-10)--(15,-10),rgb(0.1,0.35,0.1),MidArrow);
      
      label("$ = $",(70,15));

      draw((90,60)--(90,-10),red);
      draw((125,60)--(125,0),red);
      draw((155,60)--(155,0),red);
      draw((185,60)--(185,0),red);
      fill(ellipse((140,60),50,30),pink);
      draw(ellipse((140,60),50,30),red+linewidth(3));
      label("$C$",(140,60));
      draw(arc((125,-10),(105,-10),(125,10),CW),red);
      draw(arc((125,-10),(135,-10),(115,-10)),red);
      draw(arc((155,-10),(165,-10),(145,-10)),red);
      draw(arc((185,-10),(195,-10),(175,-10)),red);
      draw((80,-10)--(200,-10),rgb(0.1,0.35,0.1)+linewidth(2));
      draw((125,-10)--(155,-10),rgb(0.1,0.35,0.1),MidArrow);

      label("$ + \ldots + $",(220,15));
      
      draw((250,60)--(250,-10),red);
      draw((285,60)--(285,0),red);
      draw((315,60)--(315,0),red);
      draw((345,60)--(345,0),red);
      fill(ellipse((300,60),50,30),pink);
      draw(ellipse((300,60),50,30),red+linewidth(3));
      label("$C$",(300,60));
      draw((280,10)--(340,10),white+linewidth(3));
      draw((284,10)--(345,10),red);
      draw(arc((285,-10),(265,-10),(285,10),CW),red);
      draw(arc((285,-10),(295,-10),(275,-10)),red);
      draw(arc((315,-10),(325,-10),(305,-10)),red);
      draw(arc((345,-10),(355,-10),(335,-10)),red);
      draw((240,-10)--(360,-10),rgb(0.1,0.35,0.1)+linewidth(2));
      draw((285,-10)--(315,-10),rgb(0.1,0.35,0.1),MidArrow);
      
    \end{asy}
    \end{center}

  We now want to move the ``bare'' first leg to the ``heavy'' $i$--th leg in the summand number $i$. The first step is an easy application of Clifford's property:

  \begin{center}
    \begin{asy}
unitsize(0.7pt);
      draw((-50,60)--(-50,-10),red);
      draw((-15,60)--(-15,0),red);
      draw((25,60)--(25,0),red);
      draw((50,60)--(50,0),red);
      fill(ellipse((0,60),50,30),pink);
      draw(ellipse((0,60),50,30),red+linewidth(3));
      label("$C$",(0,60));
      draw((-20,10)--(10,10),white+linewidth(3));
      draw((-16,10)--(25,10),red);
      label("\ldots",(5,0),red);
      draw(arc((-15,-10),(-35,-10),(-15,10),CW),red);
      draw(arc((-15,-10),(-5,-10),(-25,-10)),red);
      draw(arc((25,-10),(35,-10),(15,-10)),red);
      draw(arc((50,-10),(60,-10),(40,-10)),red);
      draw((-60,-10)--(65,-10),rgb(0.1,0.35,0.1)+linewidth(2));
      draw((-15,-10)--(15,-10),rgb(0.1,0.35,0.1),MidArrow);

      label("$= - $",(70,15));

      draw((90,60)--(90,10),red);
      draw(arc((100,10),(90,10),100+10*I - 10* exp(I*pi/4)),red);
      draw((100+10*I - 10* exp(I*pi/4))--(100-10*I+10*exp(I*pi/4)),red);
      draw(arc((100,-10),(110,-10),100-10*I+10*exp(I*pi/4)),red);
      draw((125,60)--(125,0),red);
      draw((165,60)--(165,0),red);
      draw((190,60)--(190,0),red);
      fill(ellipse((140,60),50,30),pink);
      draw(ellipse((140,60),50,30),red+linewidth(3));
      label("$C$",(140,60));
      draw((120,10)--(150,10),white+linewidth(3));
      draw(arc((110,-10),(90,-10),(110,10),CW),white+linewidth(3));
      draw((108,10)--(165,10),red);
      label("\ldots",(145,0),red);
      draw(arc((110,-10),(90,-10),(110,10),CW),red);
      draw(arc((125,-10),(135,-10),(115,-10)),red);
      draw(arc((165,-10),(175,-10),(155,-10)),red);
      draw(arc((190,-10),(200,-10),(180,-10)),red);
      draw((80,-10)--(205,-10),rgb(0.1,0.35,0.1)+linewidth(2));
      draw((125,-10)--(155,-10),rgb(0.1,0.35,0.1),MidArrow);
      
    \end{asy}
  \end{center}
  
  because the correction term vanishes by Casimir symmetry:

  \begin{center}
    \begin{asy}
unitsize(0.7pt);
      label("$2$",(-70,15));
      draw((-50,60)--(-50,10),red+linewidth(1.5));
      draw((-15,60)--(-15,0),red);
      draw((25,60)--(25,0),red+linewidth(1.5));
      draw((50,60)--(50,0),red);
      fill(ellipse((0,60),50,30),pink);
      draw(ellipse((0,60),50,30),red+linewidth(3));
      label("$C$",(0,60));
      draw((-20,20)--(10,20),white+linewidth(4));
      draw((-21,20)--(25,20),red+linewidth(2));
      draw(arc((-20,10),(-30,10),(-20,20),CW),red+linewidth(1.5));
      draw(arc((-40,10),(-50,10),(-30,10)),red+linewidth(1.5));
      label("\ldots",(5,0),red);
      draw(arc((-15,-10),(-5,-10),(-25,-10)),red);
      draw(arc((25,-10),(35,-10),(15,-10)),red);
      draw(arc((50,-10),(60,-10),(40,-10)),red);
      draw((-60,-10)--(65,-10),rgb(0.1,0.35,0.1)+linewidth(2));
      draw((-15,-10)--(15,-10),rgb(0.1,0.35,0.1),MidArrow);

      label("$= 0$",(70,15));

    \end{asy}
  \end{center}

  (here, the antisymmetric part which is killed by contraction with symmetric Casimir is highlighted). Applying the invariance property of $\Gamma$--matrices $i-1$ times, and pairing it with the same symmetric--antisymmetric cancellation as before, we transform the $i$--th summand to the form

  \begin{center}
    \begin{asy}
unitsize(0.7pt);
      label("$ - $",(-70,15));

      draw((-50,60)--(-50,10),red);
      draw(arc((-40,10),(-50,10),-40+10*I - 10* exp(I*pi/4)),red);
      draw((-40+10*I - 10* exp(I*pi/4))--(-40-10*I+10*exp(I*pi/4)),red);
      draw(arc((-40,-10),(-30,-10),-40-10*I+10*exp(I*pi/4)),red);
      draw((-15,60)--(-15,0),red);
      draw((25,60)--(25,0),red);
      draw((50,60)--(50,0),red);
      fill(ellipse((0,60),50,30),pink);
      draw(ellipse((0,60),50,30),red+linewidth(3));
      label("$C$",(0,60));
      draw((-20,10)--(10,10),white+linewidth(3));
      draw(arc((-30,-10),(-50,-10),(-30,10),CW),white+linewidth(3));
      draw((-32,10)--(25,10),red);
      label("\ldots",(5,0),red);
      draw(arc((-30,-10),(-50,-10),(-30,10),CW),red);
      draw(arc((-15,-10),(-5,-10),(-25,-10)),red);
      draw(arc((25,-10),(35,-10),(15,-10)),red);
      draw(arc((50,-10),(60,-10),(40,-10)),red);
      draw((-60,-10)--(65,-10),rgb(0.1,0.35,0.1)+linewidth(2));
      draw((-15,-10)--(15,-10),rgb(0.1,0.35,0.1),MidArrow);

      label("$ = -$", (70,15));

      draw((90,60)--(90,30),red);
      draw(arc((100,30),(90,30),(100,20)),red);
      draw((110,60)--(110,0),red);
      draw((165,60)--(165,0),red);
      draw((190,60)--(190,0),red);
      fill(ellipse((140,60),50,30),pink);
      draw(ellipse((140,60),50,30),red+linewidth(3));
      label("$C$",(140,60));
      draw((110,10)--(150,10),white+linewidth(3));
      draw(arc((110,-10),(90,-10),(110,10),CW),white+linewidth(3));
      draw((108,10)--(165,10),red);
      draw(arc((110,-10),(90,-10),(110,10),CW),red);
      draw((102,20)--(118,20),white+linewidth(3));
      draw((130,-8)--(130,15),white+linewidth(3));
      draw((100,20)--(120,20),red);
      draw(arc((120,10),(120,20),(130,10),CW),red);
      draw((130,10)--(130,-10),red);
      label("\ldots",(145,0),red);
      draw(arc((110,-10),(120,-10),(95,-10)),red);
      draw(arc((165,-10),(175,-10),(135,-10)),red);
      draw(arc((190,-10),(200,-10),(180,-10)),red);
      draw((80,-10)--(205,-10),rgb(0.1,0.35,0.1)+linewidth(2));
      draw((125,-10)--(155,-10),rgb(0.1,0.35,0.1),MidArrow);

      label("$ = -$", (210,15));

      draw((250,60)--(250,0),red);
      draw((270,60)--(270,-10),red);
      draw((305,60)--(305,0),red);
      draw((330,60)--(330,0),red);
      fill(ellipse((280,60),50,30),pink);
      draw(ellipse((280,60),50,30),red+linewidth(3));
      label("$C$",(280,60));
      draw((250,10)--(290,10),white+linewidth(3));
      draw(arc((250,-10),(230,-10),(250,10),CW),white+linewidth(3));
      draw((248,10)--(305,10),red);
      label("\ldots",(285,0),red);
      draw(arc((250,-10),(230,-10),(250,10),CW),red);
      draw(arc((250,-10),(260,-10),(235,-10)),red);
      draw(arc((305,-10),(315,-10),(295,-10)),red);
      draw(arc((330,-10),(340,-10),(320,-10)),red);
      draw((220,-10)--(345,-10),rgb(0.1,0.35,0.1)+linewidth(2));
      draw((265,-10)--(295,-10),rgb(0.1,0.35,0.1),MidArrow);

      label("$ = \ldots $",(350,15));

    \end{asy}
  \end{center}

  \begin{center}
    \begin{asy}
unitsize(0.7pt);
      label("$ = - $",(-90,15));

      draw((-30,60)--(-30,0),red);
      draw((10,60)--(10,-10),red);
      draw((25,60)--(25,0),red);
      draw((50,60)--(50,0),red);
      fill(ellipse((0,60),50,30),pink);
      draw(ellipse((0,60),50,30),red+linewidth(3));
      label("$C$",(0,60));
      draw((-20,10)--(10,10),white+linewidth(3));
      draw(arc((-30,-10),(-50,-10),(-30,10),CW),white+linewidth(3));
      draw((-32,10)--(25,10),red);
      label("\ldots",(-5,0),red);
      draw(arc((-30,-10),(-50,-10),(-30,10),CW),red);
      draw(arc((-30,-10),(-20,-10),(-40,-10)),red);
      draw(arc((25,-10),(35,-10),(15,-10)),red);
      draw(arc((50,-10),(60,-10),(40,-10)),red);
      draw((-60,-10)--(65,-10),rgb(0.1,0.35,0.1)+linewidth(2));
      draw((-15,-10)--(15,-10),rgb(0.1,0.35,0.1),MidArrow);

    \end{asy}
  \end{center}

  which by invariance property is the same as

  \begin{center}
    \begin{asy}
unitsize(0.7pt);
      label("$ - $",(-90,15));

      draw((-30,60)--(-30,0),red);
      draw((25,10)--(25,-10),red);
      draw((10,10)--(10,0),red);
      draw((50,60)--(50,0),red);
      draw((25,60)--(25,30),red);
      draw(arc((20,10),(25,10),(20,10)+(1+I)*5/sqrt(2)),red);
      draw(arc((15,10),(10,10),(15,10)+(-1+I)*5/sqrt(2),CW),red);
      draw(arc((20,30),(25,30),(20,30)+(1-I)*5/sqrt(2),CW),red);
      draw(arc((15,30),(10,30),(15,30)+(-1-I)*5/sqrt(2)),red);
      draw(((20,30)+(1-I)*5/sqrt(2)) -- ((15,10)+(-1+I)*5/sqrt(2)),red);
      fill(circle((17.5,20),3),white);
      draw(((15,30)+(-1-I)*5/sqrt(2))--((20,10)+(1+I)*5/sqrt(2)),red);
      fill(ellipse((0,60),50,30),pink);
      draw(ellipse((0,60),50,30),red+linewidth(3));
      label("$C$",(0,60));
      draw((-20,10)--(0,10),white+linewidth(3));
      draw(arc((-30,-10),(-50,-10),(-30,10),CW),white+linewidth(3));
      draw((-32,10)--(10,10),red);
      label("\ldots",(-10,0),red);
      draw(arc((-30,-10),(-50,-10),(-30,10),CW),red);
      draw(arc((-30,-10),(-20,-10),(-40,-10)),red);
      draw(arc((10,-10),(20,-10),(0,-10)),red);
      draw(arc((50,-10),(60,-10),(40,-10)),red);
      draw((-60,-10)--(65,-10),rgb(0.1,0.35,0.1)+linewidth(2));
      draw((-15,-10)--(15,-10),rgb(0.1,0.35,0.1),MidArrow);

      label("$+ 4 $",(100,15));

      draw((150,60)--(150,0),red);
      draw((205,60)--(205,-10),red);
      draw((190,60)--(190,10),red);
      draw(arc((200,10),(190,10),(200,0)),red);
      draw((200,0)--(205,0),red);
      draw((230,60)--(230,0),red);
      fill(ellipse((180,60),50,30),pink);
      draw(ellipse((180,60),50,30),red+linewidth(3));
      label("$C$",(180,60));
      draw((160,10)--(202,10),white+linewidth(3));
      draw(arc((150,-10),(130,-10),(150,10),CW),white+linewidth(3));
      draw((148,10)--(205,10),red);
      label("\ldots",(175,0),red);
      draw(arc((150,-10),(130,-10),(150,10),CW),red);
      draw(arc((150,-10),(160,-10),(140,-10)),red);
      draw(arc((230,-10),(240,-10),(220,-10)),red);
      draw((125,-10)--(245,-10),rgb(0.1,0.35,0.1)+linewidth(2));
      draw((165,-10)--(195,-10),rgb(0.1,0.35,0.1),MidArrow);

    \end{asy}
  \end{center}

  Now the ``problematic'' second term in this formula can be transformed in the following fashion:

  \begin{center}
    \begin{asy}
unitsize(0.7pt);
      draw((-30,60)--(-30,0),red);
      draw((25,60)--(25,-10),red);
      draw((10,60)--(10,10),red);
      draw(arc((20,10),(10,10),(20,0)),red);
      draw((20,0)--(25,0),red);
      draw((50,60)--(50,0),red);
      fill(ellipse((0,60),50,30),pink);
      draw(ellipse((0,60),50,30),red+linewidth(3));
      label("$C$",(0,60));
      draw((-20,10)--(22,10),white+linewidth(3));
      draw(arc((-30,-10),(-50,-10),(-30,10),CW),white+linewidth(3));
      draw((-32,10)--(25,10),red);
      label("\ldots",(-5,0),red);
      draw(arc((-30,-10),(-50,-10),(-30,10),CW),red);
      draw(arc((-30,-10),(-20,-10),(-40,-10)),red);
      draw(arc((50,-10),(60,-10),(40,-10)),red);
      draw((-60,-10)--(65,-10),rgb(0.1,0.35,0.1)+linewidth(2));
      draw((-15,-10)--(15,-10),rgb(0.1,0.35,0.1),MidArrow);

      label("$ = - $",(80,15));

      draw((120,60)--(120,0),red);
      draw((175,60)--(175,-10),red);
      draw((160,60)--(160,20),red);
      draw(arc((150,20),(150,10),(160,20)),red);
      draw((200,60)--(200,0),red);
      fill(ellipse((150,60),50,30),pink);
      draw(ellipse((150,60),50,30),red+linewidth(3));
      label("$C$",(150,60));
      draw((130,10)--(148,10),white+linewidth(3));
      draw(arc((120,-10),(100,-10),(120,10),CW),white+linewidth(3));
      draw((118,10)--(150,10),red);
      draw((160,20)--(175,20),red);
      label("\ldots",(155,0),red);
      draw(arc((120,-10),(100,-10),(120,10),CW),red);
      draw(arc((120,-10),(130,-10),(110,-10)),red);
      draw(arc((200,-10),(210,-10),(190,-10)),red);
      draw((95,-10)--(215,-10),rgb(0.1,0.35,0.1)+linewidth(2));
      draw((135,-10)--(165,-10),rgb(0.1,0.35,0.1),MidArrow);

      label("$ = -$",(230,15));

      draw((270,60)--(270,0),red);
      draw((325,60)--(325,-10),red);
      draw((350,60)--(350,0),red);
      fill(ellipse((300,60),50,30),pink);
      draw(ellipse((300,60),50,30),red+linewidth(3));
      label("$C$",(300,60));
      draw((260,15)--(300,15),white+linewidth(3));
      draw((250,15)--(325,15),red);
      label("\ldots",(305,0),red);
      draw((250,-10)--(250,60),red);
      draw(arc((270,-10),(280,-10),(260,-10)),red);
      draw(arc((350,-10),(360,-10),(340,-10)),red);
      draw((245,-10)--(365,-10),rgb(0.1,0.35,0.1)+linewidth(2));
      draw((285,-10)--(315,-10),rgb(0.1,0.35,0.1),MidArrow);

  \end{asy}
  \end{center}

  \begin{center}
    \begin{asy}
unitsize(0.7pt);
      draw((-30,60)--(-30,0),red);
      draw((25,60)--(25,-10),red);
      draw((50,60)--(50,0),red);
      fill(ellipse((0,60),50,30),pink);
      draw(ellipse((0,60),50,30),red+linewidth(3));
      label("$C$",(0,60));
      draw((-40,20)--(0,20),white+linewidth(3));
      draw((-50,20)--(25,20),red);
      label("\ldots",(5,0),red);
      draw((-50,-10)--(-50,60),red);
      draw(arc((-30,-10),(-20,-10),(-40,-10)),red);
      draw(arc((50,-10),(60,-10),(40,-10)),red);
      draw((-55,-10)--(65,-10),rgb(0.1,0.35,0.1)+linewidth(2));
      draw((-15,-10)--(15,-10),rgb(0.1,0.35,0.1),MidArrow);

      label("$ = \frac{1}{2}$",(75,15));

      draw((110,60)--(110,0),red);
      draw((165,60)--(165,-10),red);
      draw((190,60)--(190,0),red);
      fill(ellipse((140,60),50,30),pink);
      draw(ellipse((140,60),50,30),red+linewidth(3));
      label("$C$",(140,60));
      draw((100,20)--(140,20),white+linewidth(3));
      draw((90,20)--(165,20),red);
      label("\ldots",(145,0),red);
      draw((90,20)--(90,60),red);
      draw(arc((100,20),(90,20),(100,10)),red);
      draw((105,10)--(115,10),white+linewidth(3));
      draw((100,10)--(110,10),red);
      draw(arc((110,-10),(130,-10),(110,10)),red);
      draw(arc((110,-10),(120,-10),(100,-10)),red);
      draw(arc((190,-10),(200,-10),(180,-10)),red);
      draw((85,-10)--(205,-10),rgb(0.1,0.35,0.1)+linewidth(2));
      draw((125,-10)--(155,-10),rgb(0.1,0.35,0.1),MidArrow);

      label("$ + \frac{1}{2}$",(215,15));

      draw((230,60)--(230,10),red);
      draw((250,60)--(250,10),red);
      draw((305,60)--(305,-10),red);
      draw((330,60)--(330,0),red);
      fill(ellipse((280,60),50,30),pink);
      draw(ellipse((280,60),50,30),red+linewidth(3));
      label("$C$",(280,60));
      draw((240,20)--(280,20),white+linewidth(3));
      draw((230,20)--(305,20),red);
      label("\ldots",(275,0),red);
      draw(arc((240,10),(230,10),(250,10)),red);
      draw((240,0)--(240,-10),red);;
      draw(arc((330,-10),(340,-10),(320,-10)),red);
      //draw((299,13)--(233,-9),white+linewidth(3));
      //draw((305,15)--(230,-10),red);
      //draw((236,13)--(302,-9),white+linewidth(3));
      //draw((230,15)--(305,-10),red);
      draw((225,-10)--(345,-10),rgb(0.1,0.35,0.1)+linewidth(2));
      draw((265,-10)--(295,-10),rgb(0.1,0.35,0.1),MidArrow);

      label("$+$",(355,15));

    \end{asy}
  \end{center}
  
  \begin{center}
    \begin{asy}
unitsize(0.7pt);
      label("$ + \frac{1}{2}$",(-65,15));

      draw((-50,60)--(-50,-10),red);
      draw((5,60)--(5,0),red);
      draw((25,60)--(25,20),red);
      draw((50,60)--(50,0),red);
      fill(ellipse((0,60),50,30),pink);
      draw(ellipse((0,60),50,30),red+linewidth(3));
      label("$C$",(0,60));
      draw((-40,20)--(20,20),white+linewidth(3));
      draw((-50,20)--(25,20),red);
      label("\ldots",(-35,0),red);
      draw(arc((15,20),(25,20),(15,10),CW),red);
      draw((0,10)--(10,10),white+linewidth(3));
      draw((15,10)--(5,10),red);
      draw(arc((5,-10),(5,10),(-15,-10)),red);
      draw(arc((5,-10),(15,-10),(-5,-10)),red);
      draw(arc((50,-10),(60,-10),(40,-10)),red);
      draw((-55,-10)--(65,-10),rgb(0.1,0.35,0.1)+linewidth(2));
      draw((-15,-10)--(15,-10),rgb(0.1,0.35,0.1),MidArrow);

      label("$ - \frac{1}{2}$",(75,15));

      draw((95,60)--(95,-10),red);
      draw((150,60)--(150,10),red);
      draw((170,60)--(170,10),red);
      draw((195,60)--(195,0),red);
      fill(ellipse((145,60),50,30),pink);
      draw(ellipse((145,60),50,30),red+linewidth(3));
      label("$C$",(145,60));
      draw((105,20)--(165,20),white+linewidth(3));
      draw((95,20)--(170,20),red);
      label("\ldots",(130,0),red);
      draw(arc((160,10),(170,10),(150,10),CW),red);
      draw((160,0)--(160,-10),red);
      draw(arc((195,-10),(205,-10),(185,-10)),red);
      draw((90,-10)--(210,-10),rgb(0.1,0.35,0.1)+linewidth(2));
      draw((130,-10)--(160,-10),rgb(0.1,0.35,0.1),MidArrow);
    \end{asy}
  \end{center}
  
  By symmetry of Casimir, the terms with a wineglass
  \begin{asy}
unitsize(0.7pt);
    draw((-10,20)--(-10,10),red);
    draw((10,20)--(10,10),red);
    draw((-5,15)--(15,15),white+linewidth(3));
    draw((-10,15)--(20,15),red);
    draw(arc((0,10),(10,10),(-10,10),CW),red);
    draw((0,0)--(0,-10),red);
    draw((-15,-10)--(15,-10),rgb(0.1,0.35,0.1)+linewidth(2));
  \end{asy}
  cancel each other out, while in other terms the distance between $H$--like legs
  \begin{asy}
unitsize(0.7pt);
    draw((-25,10)--(-25,-10),red);
    draw((25,10)--(25,-10),red);
    draw((-25,0)--(25,0),red);
    label("\ldots",(0,-5),red);
    draw((-30,-10)--(30,-10),rgb(0.1,0.35,0.1)+linewidth(2));
  \end{asy}
  decreases by one. Therefore, by proceeding in the same fashion, we can eventually reduce the contribution in question to a linear combination of terms like

  \begin{center}
    \begin{asy}
unitsize(0.7pt);
      draw((-50,60)--(-50,0),red);
      draw((10,60)--(10,-10),red);
      draw((-10,60)--(-10,-10),red);
      draw((50,60)--(50,0),red);
      fill(ellipse((0,60),50,30),pink);
      draw(ellipse((0,60),50,30),red+linewidth(3));
      label("$C$",(0,60));
      draw((-10,10)--(10,10),red);
      label("\ldots",(-20,0),red);
      label("\ldots",(20,0),red);
      draw(arc((-50,-10),(-40,-10),(-60,-10)),red);
      draw(arc((50,-10),(60,-10),(40,-10)),red);
      draw((-65,-10)--(65,-10),rgb(0.1,0.35,0.1)+linewidth(2));
      draw((-15,-10)--(15,-10),rgb(0.1,0.35,0.1),MidArrow);

      label("$ = \frac{1}{2}$",(75,15));

      draw((105,60)--(105,0),red);
      draw((165,60)--(165,-10),red);
      draw((145,60)--(145,-10),red);
      draw((205,60)--(205,0),red);
      fill(ellipse((155,60),50,30),pink);
      draw(ellipse((155,60),50,30),red+linewidth(3));
      label("$C$",(155,60));
      draw((145,10)--(165,10),red);
      label("\ldots",(135,0),red);
      label("\ldots",(175,0),red);
      draw(arc((105,-10),(115,-10),(95,-10)),red);
      draw(arc((205,-10),(215,-10),(195,-10)),red);
      draw((90,-10)--(220,-10),rgb(0.1,0.35,0.1)+linewidth(2));
      draw((140,-10)--(170,-10),rgb(0.1,0.35,0.1),MidArrow);

      label("$ + \frac{1}{2}$",(230,15));

      draw((260,60)--(260,0),red);
      draw((320,60)--(320,10),red);
      draw((300,60)--(300,10),red);
      draw((320,10)--(300,-10),red);
      draw((305,5)--(315,-5),white+linewidth(3));
      draw((300,10)--(320,-10),red);
      draw((360,60)--(360,0),red);
      fill(ellipse((310,60),50,30),pink);
      draw(ellipse((310,60),50,30),red+linewidth(3));
      label("$C$",(310,60));
      draw((300,10)--(320,10),red);
      label("\ldots",(290,0),red);
      label("\ldots",(330,0),red);
      draw(arc((260,-10),(270,-10),(250,-10)),red);
      draw(arc((360,-10),(370,-10),(350,-10)),red);
      draw((245,-10)--(375,-10),rgb(0.1,0.35,0.1)+linewidth(2));
      draw((295,-10)--(325,-10),rgb(0.1,0.35,0.1),MidArrow);

      label("$=$",(385,15));
      
    \end{asy}
  \end{center}

  \begin{center}
    \begin{asy}
unitsize(0.7pt);
      label("$=$",(-75,15));
      
      draw((-50,60)--(-50,0),red);
      draw((10,60)--(10,10),red);
      draw((-10,60)--(-10,10),red);
      draw((50,60)--(50,0),red);
      fill(ellipse((0,60),50,30),pink);
      draw(ellipse((0,60),50,30),red+linewidth(3));
      label("$C$",(0,60));
      draw((-10,10)--(10,10),red);
      draw(arc((0,10),(-10,10),(10,10)),red);
      label("\ldots",(-20,0),red);
      label("\ldots",(20,0),red);
      draw(arc((-50,-10),(-40,-10),(-60,-10)),red);
      draw(arc((50,-10),(60,-10),(40,-10)),red);
      draw((-65,-10)--(65,-10),rgb(0.1,0.35,0.1)+linewidth(2));
      draw((-15,-10)--(15,-10),rgb(0.1,0.35,0.1),MidArrow);

      label("$ - \frac{1}{2}$",(75,15));

      draw((105,60)--(105,0),red);
      draw((165,60)--(165,10),red);
      draw((145,60)--(145,10),red);
      draw((165,10)--(145,-10),red);
      draw((145,5)--(165,-5),white+linewidth(3));
      draw((145,10)--(165,-10),red);
      draw((205,60)--(205,0),red);
      fill(ellipse((155,60),50,30),pink);
      draw(ellipse((155,60),50,30),red+linewidth(3));
      label("$C$",(155,60));
      draw((145,10)--(165,10),red);
      label("\ldots",(135,0),red);
      label("\ldots",(175,0),red);
      draw(arc((105,-10),(115,-10),(95,-10)),red);
      draw(arc((205,-10),(215,-10),(195,-10)),red);
      draw((90,-10)--(220,-10),rgb(0.1,0.35,0.1)+linewidth(2));
      draw((140,-10)--(170,-10),rgb(0.1,0.35,0.1),MidArrow);

      label("$ - \frac{1}{2}$",(230,15));

      draw((260,60)--(260,0),red);
      draw((320,60)--(320,-10),red);
      draw((300,60)--(300,-10),red);
      draw((360,60)--(360,0),red);
      fill(ellipse((310,60),50,30),pink);
      draw(ellipse((310,60),50,30),red+linewidth(3));
      label("$C$",(310,60));
      draw((300,10)--(320,10),red);
      label("\ldots",(290,0),red);
      label("\ldots",(330,0),red);
      draw(arc((260,-10),(270,-10),(250,-10)),red);
      draw(arc((360,-10),(370,-10),(350,-10)),red);
      draw((245,-10)--(375,-10),rgb(0.1,0.35,0.1)+linewidth(2));
      draw((295,-10)--(325,-10),rgb(0.1,0.35,0.1),MidArrow);

      label("$=$",(385,15));
    \end{asy}
  \end{center}

  \begin{center}
    \begin{asy}
unitsize(0.7pt);
      label("$= \frac{1}{2}$",(-80,15));
      
      draw((-50,60)--(-50,0),red);
      draw((10,60)--(10,10),red);
      draw((-10,60)--(-10,10),red);
      draw((50,60)--(50,0),red);
      fill(ellipse((0,60),50,30),pink);
      draw(ellipse((0,60),50,30),red+linewidth(3));
      label("$C$",(0,60));
      draw((-10,10)--(10,10),red);
      draw(arc((0,10),(-10,10),(10,10)),red);
      label("\ldots",(-20,0),red);
      label("\ldots",(20,0),red);
      draw(arc((-50,-10),(-40,-10),(-60,-10)),red);
      draw(arc((50,-10),(60,-10),(40,-10)),red);
      draw((-65,-10)--(65,-10),rgb(0.1,0.35,0.1)+linewidth(2));
      draw((-15,-10)--(15,-10),rgb(0.1,0.35,0.1),MidArrow);
      
    \end{asy}
  \end{center}
  We observe that this term is reduced to the action of an invariant operator of degree $n-2$. By inductive argument, this operator acts like a scalar. Therefore,

  \begin{center}
    \begin{asy}
unitsize(0.7pt);
        draw((-30,60)--(-30,10),red);
      draw((25,60)--(25,0),red);
      draw((50,60)--(50,10),red);
      fill(ellipse((0,60),50,30),pink);
      draw(ellipse((0,60),50,30),red+linewidth(3));
      label("$C$",(0,60));
      draw((-40,20)--(0,20),white+linewidth(3));
      draw((-50,20)--(25,20),red);
      label("\ldots",(5,10),red);
      draw((-50,0)--(-50,60),red);
      draw(arc((-30,0),(-20,0),(-40,0)),red);
      draw(arc((50,0),(60,0),(40,0)),red);
      draw((-55,0)--(65,0),rgb(0.1,0.35,0.1)+linewidth(2));
      draw((-15,0)--(15,0),rgb(0.1,0.35,0.1),MidArrow);

      label("$ = $", (75,10));

      label("$\lambda$", (120,10),rgb(0.1,0.35,0.1));
      draw((90,0)--(150,0),rgb(0.1,0.35,0.1)+linewidth(2));
      draw((105,0)--(135,0),rgb(0.1,0.35,0.1),MidArrow);

    \end{asy}
  \end{center}

  In terms of original operator, it means

  \begin{center}
    \begin{asy}
unitsize(0.7pt);
      usepackage("amsmath");
      
      draw((-45,60)--(-45,0),red);
      draw((-15,60)--(-15,0),red);
      draw((15,60)--(15,0),red);
      draw((45,60)--(45,0),red);
      fill(ellipse((0,60),50,30),pink);
      draw(ellipse((0,60),50,30),red+linewidth(3));
      label("$C$",(0,60));
      draw(arc((-45,-10),(-35,-10),(-55,-10)),red);
      draw(arc((-15,-10),(-5,-10),(-25,-10)),red);
      draw(arc((15,-10),(25,-10),(5,-10)),red);
      draw(arc((45,-10),(55,-10),(35,-10)),red);
      draw((-60,-10)--(60,-10),rgb(0.1,0.35,0.1)+linewidth(2));
      draw((-15,-10)--(15,-10),rgb(0.1,0.35,0.1),MidArrow);
      
      label("$ = $",(70,12));

      draw((190,60)--(190,-10),red);
      draw((100,60)--(100,0),red);
      draw((130,60)--(130,0),red);
      draw((160,60)--(160,0),red);
      fill(ellipse((140,60),50,30),pink);
      draw(ellipse((140,60),50,30),red+linewidth(3));
      label("$C$",(140,60));
      draw(arc((100,-10),(80,-10),(100,10),CW),red);
      draw(arc((100,-10),(110,-10),(90,-10)),red);
      draw(arc((130,-10),(140,-10),(120,-10)),red);
      draw(arc((160,-10),(170,-10),(150,-10)),red);
      draw((80,-10)--(200,-10),rgb(0.1,0.35,0.1)+linewidth(2));
      draw((125,-10)--(155,-10),rgb(0.1,0.35,0.1),MidArrow);

      label("$ + \ldots + $",(220,12));
      
      draw((350,60)--(350,-10),red);
      draw((260,60)--(260,0),red);
      draw((290,60)--(290,0),red);
      draw((320,60)--(320,0),red);
      fill(ellipse((300,60),50,30),pink);
      draw(ellipse((300,60),50,30),red+linewidth(3));
      label("$C$",(300,60));
      draw((255,10)--(315,10),white+linewidth(3));
      draw((259,10)--(320,10),red);
      draw(arc((260,-10),(240,-10),(260,10),CW),red);
      draw(arc((260,-10),(270,-10),(250,-10)),red);
      draw(arc((290,-10),(300,-10),(280,-10)),red);
      draw(arc((320,-10),(330,-10),(310,-10)),red);
      draw((240,-10)--(360,-10),rgb(0.1,0.35,0.1)+linewidth(2));
      draw((285,-10)--(315,-10),rgb(0.1,0.35,0.1),MidArrow);

      label("$+$",(370,12));

      label("$\left( \sum\limits_{i} \lambda_i \right)$",(405,12),rgb(0.1,0.35,0.1));
      draw((385,-10)--(425,-10),rgb(0.1,0.35,0.1)+linewidth(2));
      draw((390,-10)--(420,-10),rgb(0.1,0.35,0.1),MidArrow);

      label("$=$",(440,12));
      
    \end{asy}
  \end{center}
  
  \begin{center}
    \begin{asy}
unitsize(0.7pt);
      usepackage("amsmath");

      label("$ = -$",(-70,12));

      draw((50,60)--(50,-10),red);
      draw((-40,60)--(-40,0),red);
      draw((-10,60)--(-10,0),red);
      draw((20,60)--(20,0),red);
      fill(ellipse((0,60),50,30),pink);
      draw(ellipse((0,60),50,30),red+linewidth(3));
      label("$C$",(0,60));
      draw((-45,10)--(25,10),white+linewidth(3));
      draw((-41,10)--(50,10),red);
      draw(arc((-40,-10),(-60,-10),(-40,10),CW),red);
      draw(arc((-40,-10),(-30,-10),(-50,-10)),red);
      draw(arc((-10,-10),(0,-10),(-20,-10)),red);
      draw(arc((20,-10),(30,-10),(10,-10)),red);
      draw((-60,-10)--(60,-10),rgb(0.1,0.35,0.1)+linewidth(2));
      draw((-15,-10)--(15,-10),rgb(0.1,0.35,0.1),MidArrow);

      label("$ + $",(70,12));
      
      label("$\left(\sum\limits_{i} \lambda_i \right)$",(105,12),rgb(0.1,0.35,0.1));
      draw((85,-10)--(125,-10),rgb(0.1,0.35,0.1)+linewidth(2));
      draw((90,-10)--(120,-10),rgb(0.1,0.35,0.1),MidArrow);

    \end{asy}
  \end{center}

  The operator on the left can be rewritten as

  \begin{center}
    \begin{asy}
unitsize(0.7pt);
      draw((50,60)--(50,-10),red);
      draw((-40,60)--(-40,0),red);
      draw((-10,60)--(-10,0),red);
      draw((20,60)--(20,0),red);
      fill(ellipse((0,60),50,30),pink);
      draw(ellipse((0,60),50,30),red+linewidth(3));
      label("$C$",(0,60));
      draw((-45,10)--(25,10),white+linewidth(3));
      draw((-41,10)--(50,10),red);
      draw(arc((-40,-10),(-60,-10),(-40,10),CW),red);
      draw(arc((-40,-10),(-30,-10),(-50,-10)),red);
      draw(arc((-10,-10),(0,-10),(-20,-10)),red);
      draw(arc((20,-10),(30,-10),(10,-10)),red);
      draw((-60,-10)--(60,-10),rgb(0.1,0.35,0.1)+linewidth(2));
      draw((-15,-10)--(15,-10),rgb(0.1,0.35,0.1),MidArrow);

      label("$= -$",(70,15));
      
      draw((190,60)--(190,-10),red);
      draw((90,60)--(90,-10),red);
      draw((120,60)--(120,0),red);
      draw((160,60)--(160,0),red);
      fill(ellipse((140,60),50,30),pink);
      draw(ellipse((140,60),50,30),red+linewidth(3));
      label("$C$",(140,60));
      draw((105,10)--(165,10),white+linewidth(3));
      draw((90,10)--(190,10),red);
      draw(arc((120,-10),(130,-10),(110,-10)),red);
      draw(arc((160,-10),(170,-10),(150,-10)),red);
      draw((80,-10)--(200,-10),rgb(0.1,0.35,0.1)+linewidth(2));
      draw((125,-10)--(155,-10),rgb(0.1,0.35,0.1),MidArrow);

      label("$+$",(210,15));

      draw((330,60)--(330,-10),red);
      draw((230,60)--(230,0),red);
      draw((270,60)--(270,0),red);
      draw((300,60)--(300,0),red);
      fill(ellipse((280,60),50,30),pink);
      draw(ellipse((280,60),50,30),red+linewidth(3));
      label("$C$",(280,60));
      draw((265,10)--(305,10),white+linewidth(3));
      draw((269,10)--(330,10),red);
      draw(arc((230,-10),(240,-10),(220,-10)),red);
      draw(arc((270,-10),(250,-10),(270,10),CW),red);
      draw(arc((270,-10),(280,-10),(260,-10)),red);
      draw(arc((300,-10),(310,-10),(290,-10)),red);
      draw((220,-10)--(340,-10),rgb(0.1,0.35,0.1)+linewidth(2));
      draw((265,-10)--(295,-10),rgb(0.1,0.35,0.1),MidArrow);

      label("$ = \ldots$",(360,15));
    \end{asy}
  \end{center}

  \begin{center}
    \begin{asy}
unitsize(0.7pt);
      label("$= -$",(-70,15));
      
      draw((50,60)--(50,-10),red);
      draw((-50,60)--(-50,-10),red);
      draw((-20,60)--(-20,0),red);
      draw((20,60)--(20,0),red);
      fill(ellipse((0,60),50,30),pink);
      draw(ellipse((0,60),50,30),red+linewidth(3));
      label("$C$",(0,60));
      draw((-35,10)--(25,10),white+linewidth(3));
      draw((-50,10)--(50,10),red);
      draw(arc((-20,-10),(-10,-10),(-30,-10)),red);
      draw(arc((20,-10),(30,-10),(10,-10)),red);
      draw((-60,-10)--(60,-10),rgb(0.1,0.35,0.1)+linewidth(2));
      draw((-15,-10)--(15,-10),rgb(0.1,0.35,0.1),MidArrow);

      label("$+$",(70,15));

      draw((190,60)--(190,-10),red);
      draw((90,60)--(90,0),red);
      draw((120,60)--(120,-10),red);
      draw((160,60)--(160,0),red);
      fill(ellipse((140,60),50,30),pink);
      draw(ellipse((140,60),50,30),red+linewidth(3));
      label("$C$",(140,60));
      draw((135,10)--(165,10),white+linewidth(3));
      draw((120,10)--(190,10),red);
      draw(arc((90,-10),(100,-10),(80,-10)),red);
      draw(arc((160,-10),(170,-10),(150,-10)),red);
      draw((80,-10)--(200,-10),rgb(0.1,0.35,0.1)+linewidth(2));
      draw((125,-10)--(155,-10),rgb(0.1,0.35,0.1),MidArrow);

      label("$+\ldots+$",(220,15));
      
      draw((255,60)--(255,0),red);
      draw((285,60)--(285,0),red);
      draw((315,60)--(315,0),red);
      draw((345,60)--(345,0),red);
      fill(ellipse((300,60),50,30),pink);
      draw(ellipse((300,60),50,30),red+linewidth(3));
      label("$C$",(300,60));
      draw(arc((255,-10),(265,-10),(245,-10)),red);
      draw(arc((285,-10),(295,-10),(275,-10)),red);
      draw(arc((315,-10),(325,-10),(305,-10)),red);
      draw(arc((345,-10),(355,-10),(335,-10)),red);
      draw((240,-10)--(360,-10),rgb(0.1,0.35,0.1)+linewidth(2));
      draw((285,-10)--(315,-10),rgb(0.1,0.35,0.1),MidArrow);
    \end{asy}
  \end{center}

  so up to $H$--terms
  \begin{asy}
unitsize(0.7pt);
    draw((-25,10)--(-25,-10),red);
    draw((25,10)--(25,-10),red);
    draw((-25,0)--(25,0),red);
    label("\ldots",(0,-5),red);
    draw((-30,-10)--(30,-10),rgb(0.1,0.35,0.1)+linewidth(2));
  \end{asy}
  , which we already know to be scalar, it coincides with Casimir action. Plugging this back into the previous calculation and introducing a notation $\Lambda$ for all the scalar terms collected, we obtain
    
  \begin{center}
    \begin{asy}
unitsize(0.7pt);
      draw((-45,60)--(-45,10),red);
      draw((-15,60)--(-15,10),red);
      draw((15,60)--(15,10),red);
      draw((45,60)--(45,10),red);
      fill(ellipse((0,60),50,30),pink);
      draw(ellipse((0,60),50,30),red+linewidth(3));
      label("$C$",(0,60));
      draw(arc((-45,0),(-35,0),(-55,0)),red);
      draw(arc((-15,0),(-5,0),(-25,0)),red);
      draw(arc((15,0),(25,0),(5,0)),red);
      draw(arc((45,0),(55,0),(35,0)),red);
      draw((-60,0)--(60,0),rgb(0.1,0.35,0.1)+linewidth(2));
      draw((-15,0)--(15,0),rgb(0.1,0.35,0.1),MidArrow);
      
      label("$ = - $",(70,12));

      draw((95,60)--(95,10),red);
      draw((125,60)--(125,10),red);
      draw((155,60)--(155,10),red);
      draw((185,60)--(185,10),red);
      fill(ellipse((140,60),50,30),pink);
      draw(ellipse((140,60),50,30),red+linewidth(3));
      label("$C$",(140,60));
      draw(arc((95,0),(105,0),(85,0)),red);
      draw(arc((125,0),(135,0),(115,0)),red);
      draw(arc((155,0),(165,0),(145,0)),red);
      draw(arc((185,0),(195,0),(175,0)),red);
      draw((80,0)--(200,0),rgb(0.1,0.35,0.1)+linewidth(2));
      draw((125,0)--(155,0),rgb(0.1,0.35,0.1),MidArrow);

      label("$+$",(210,12));

      label("$\Lambda$",(245,12),rgb(0.1,0.35,0.1));
      draw((220,0)--(270,0),rgb(0.1,0.35,0.1)+linewidth(2));
      draw((230,0)--(260,0),rgb(0.1,0.35,0.1),MidArrow);

      label("$=$",(280,12));

      label("$\frac{1}{2} \Lambda$",(315,15),rgb(0.1,0.35,0.1));
      draw((290,0)--(340,0),rgb(0.1,0.35,0.1)+linewidth(2));
      draw((300,0)--(330,0),rgb(0.1,0.35,0.1),MidArrow);

      draw((-75,-30)--(-75,120)--(360,120)--(360,-30)--cycle,gray+linewidth(2));
      \end{asy}
  \end{center}

  \textbf{We have therefore arrived at the desired conclusion}: all Casimir operators act on spinor--of--adjoint representation like scalar multipliers, and therefore this representation is a multiplicity of a single irreducible.
  
  \section{On the origin of multiplicity}
  \label{sec:betti}

  While not containing even non--isomorphic different irreducible components, $\Spin(\ad)$ for simple Lie algebras is far from being irreducible: its only irreducible summand comes with an exponentially large multiplicity $2^{\lfloor \frac{rank}{2} \rfloor}$. We now demonstrate how this fact could be predicted on general grounds. Due to the nature of this prediction, our explanation in this section is a little bit more terse in tone then one provided previously.

  A good predictor of multiplicities is the dimension of invariant operators acting on a representation. Namely, if irrep decomposition has the form $\mathcal{R} = \bigoplus\limits_{i=1}^k \mu_i R_i$ then Schur's lemma implies
  \[ \dim \mathrm{Hom} (\mathcal{R},\mathcal{R})^{\mathfrak{g}} = \sum\limits_{i=1}^k \mu_i^2\]
  (all invariant operators have block--identity form for every $\mu_i R_i$--subspace). This means any supply of such operators yielding $N$--dimensional space of them produces a lower bound of $\sqrt{N}$ for $\mu_i$ (given we know that $k$=1). Luckily for us, such a supply is easily available in our case.

  To come up with such a supply, consider an \textit{antisymmetric} invariant tensor $A \in \mathfrak{g}^{\otimes n}$. Naturally, such a tensor can be contracted with $\gamma$--matrices:

  \begin{center}
    \begin{asy}
unitsize(0.7pt);
      draw(((-45,60))--((-45,0)),red);
      draw(((-15,60))--((-15,0)),red);
      draw(((15,60))--((15,0)),red);
      draw(((45,60))--((45,0)),red);
      fill(ellipse((0,60),50,30),blue + white + white);
      draw(ellipse((0,60),50,30),blue+linewidth(3));
      label("$A$",(0,60));
      draw((-60,0)--(50,0),rgb(0.1,0.35,0.1)+linewidth(2));
      draw((-15,0)--(15,0),rgb(0.1,0.35,0.1),MidArrow);
    \end{asy}
  \end{center}
    
  and the result, being a contraction of invariant tensors, is an invariant operator on $\Spin(\ad)$. As $A$--tensor is antisymmetric, no application of Clifford's property can reduce this operator to action of a lesser rank tensor. More generally, the filtered structure of Clifford algebras tells us that the map $\bigwedge^\bullet \mathfrak{g} \mapsto \mathrm{End}(\Spin)$ is injective for even $\dim(\mathfrak{g})$. Therefore, in this case different invariant antisymmetric tensors act on $\Spin(\ad)$ by different invariant operators. For odd $\dim(\mathfrak{g})$, Hodge--dual tensors $A$ and $\star A = (A_{\mu_1 \ldots \mu_k} \epsilon_{\mu_1 \ldots \mu_n}) e_{\mu_{k+1}} \otimes \ldots \otimes e_{\mu_{n}}$ act on spinor space in the same fashion; in particular, the contraction $\epsilon_{\mu_1 \ldots \mu_{n}} \Gamma_{\mu_1} \ldots \Gamma_{\mu_n} $ is a scalar operator (this is explicitly checkable and implies the general statement by definition of $\star$). Therefore, constructing invariant operators out of antisymmetric tensors yields a vector space of half the dimension; once again, this is the only thing that cuts the number of resulting operators. Combining these facts together, we obtain a lower bound on irrep multiplicity in the spinor--of--adjoint representation:
  \[ \mu \geqslant \sqrt{\sum\limits_{k} \dim \mathrm{Inv} (\wedge^k \mathfrak{g})}, \text{ for even }\dim\mathfrak{g}; \]
  \[ \mu \geqslant \sqrt{\frac{1}{2}\left(\sum\limits_{k} \dim \mathrm{Inv} (\wedge^k \mathfrak{g})\right)}, \text{ for odd }\dim\mathfrak{g}; \]

  The spaces of invariant antisymmetric tensors on Lie algebras are well--researched as a part of a broader subject of \emph{Lie algebra cohomology}. The relation between the subject is as follows: one of the standard realizations of Lie algebra cohomology is by Chevalley--Eilenberg complex:
  \[ \ldots \leftarrow \bigwedge{}^{k+1} \mathfrak{g}^{*} \leftarrow \bigwedge{}^{k} \mathfrak{g}^{*} \leftarrow \bigwedge{}^{k-1} \mathfrak{g}^{*} \leftarrow \ldots \]
  where the differential is antisymmetrized contraction with structure constants. For the case we are considering, that is for simple Lie algebras, $\mathfrak{g}^{*} \sim \mathfrak{g}$. This is a complex of $\mathfrak{g}$ representations, with differentials being invariant maps. Decompose $\bigwedge{}^{k} \mathfrak{g}^{*}$ into irreducible representations. Differentials join irreducible components of the same type then; therefore cohomology spaces, which are subquotients of $\bigwedge{}^{k} \mathfrak{g}^{*}$ by default, are identified with subrepresentations. As differentials are invariant maps, adjoint action with any element $g \in \mathfrak{g}$ commutes with differential and is therefore a complex map. Being linear in $g$, adjoint action can be expressed as contraction of $g$ with ``total derivative'' $\ad_g \alpha = \left(g,_{1} \sum\limits_i e_i \otimes (ad_{e_i} \alpha)\right)$ where dot product is meant to be taken with the first factor only: $(a,_{1}b\otimes c) := (a,b) c$. The totally antisymmetric part of the tensor $ \sum\limits_i e_i \otimes (ad_{e_i} \alpha)$ can be found from $\mathrm{d}\alpha$; the rest is a differential of $(g,_{1} \alpha)$:
  \[ \ad_g \alpha = (g,_{1}\mathrm{d}\alpha) + \mathrm{d} (g,_{1} \alpha) \]
  We see that the map $ad_g: \bigwedge{}^k \mathfrak{g}^{*} \rightarrow \bigwedge{}^k \mathfrak{g}^{*}$ is nullhomotopic for every $g$. Therefore the induced action on cohomology is zero, so all the nontrivial irreducible components in $\bigwedge{}^{k}\mathfrak{g}$ cancel out in Chevalley--Eilenberg complex. On the contrary, invariant elements in $\bigwedge{}^k \mathfrak{g}$ project into cohomology injectively: by invariance of differentials they can only be $\mathrm{d}$--images of invariant elements, but these ``exterior derivatives'' $\mathrm{d} \alpha \in \bigwedge{}^{k+1} \mathfrak{g}$ are completely determined by ``total derivatives'' $\sum\limits_i e_i \otimes (ad_{e_i} \alpha) \in \mathfrak{g}^{*} \otimes \bigwedge{}^{k} \mathfrak{g}$ which are zero on invariant tensors by definition. We conclude that
  \[ H^k (\mathrm{g}) \simeq  \mathrm{Inv} (\wedge^k \mathfrak{g})\]
  In particular, the \emph{Poincare polynomial} $P_\mathfrak{g} (t) = \dim H^0 (\mathfrak{g}) + t \dim H^1 (\mathfrak{g}) + t^2 \dim H^2 (\mathfrak{g}) + \ldots + t^K \dim H^{K}(\mathfrak{g})$ is a generating function for dimensions of $\mathrm{Inv} (\wedge^k \mathfrak{g})$.

  For our case, that is, of simple Lie algebras, the structure of $H^i$ is further constrained by its relation to cohomology of group manifolds. Namely, each simple Lie algebra admits a compact real form, on which Killing metric is real--valued and sign--definite; apart from base change $\mathbb{C} \mapsto \mathbb{R}$, Lie algebra cohomology is unaltered by passing to real forms. Compact real Lie algebras exponentiate to compact Lie groups such as $SU(n)$ or $SO_{\mathbb{R}}(n)$, and on groups of this kind averaging tricks can be put to a good use. In our case, suitable forms of averaging yield that group manifold cohomology (over $\mathbb{R}$) is the same as Lie algebra cohomology. This identification is mainly due to the fact that in de Rham realization only left invariant differential forms can be taken into account; such forms are completely fixed by their values on the tangent space to identity element, which evidently form the space $\bigwedge{}^{i} \mathfrak{g}$ for degree--$i$ forms. The differentials of Chevalley--Eilenberg complex are reproduced accordingly. Having dealt with that, we cite a theorem of Hopf concerning the structure of cohomology ring of a topological group:

  The cohomology ring of any topological group is generated as an exterior algebra by elements $h_{2 i + 1}$, $h_{2 j + 1}$ \ldots of odd degrees. This exterior algebra is free: all the different generator products $h_{2i+1} \wedge h_{2j+1} \wedge \ldots \wedge h_{2k+1}$ of necessarily pairwise different generators are linearly independent. In particular, Poincare polynomials of topological groups must reduce to the form
  \[ P_G(t) = (1 + t^{2i_1 + 1})(1 + t^{2 i_2  +1}) \ldots (1 + t^{2 i_k +1}) = \sum \dim \mathrm{Inv} (\bigwedge{}^{k} \mathfrak{g}) t^k\]
  for some natural numbers $i_1,i_2,\ldots,i_k$.

  In particular, by specializing Poincare polynomial at $t = 1$ we obtain that the sum of \textit{Betti numbers} $b_k = \dim \mathrm{Inv} (\bigwedge{}^{k} g)$ is a power of two.

  What are the exponents $i_1$,\ldots,$i_k$ for simple Lie groups? For the case of matrix groups $SU(n)$, $SO(n)$, $Sp(2n)$ these have been known since classical ages\cite{weyl1946classical}. The matching calculations for exceptional Lie groups were performed in \cite{chevalley1952first}; we summarize them all in a table:

  \begin{center}
    \begin{tabular}{|c|c|}
      \hline 
      Cohomology of Lie algebra... & ...is generated in degrees \\ \hline
      $sl(n)$ & 3, 5, 7, \ldots, $2 n - 1$ \\ \hline
      $so(n \text{ even})$ & 3, 7, 11, \ldots, $2 n - 5$ \textbf{and} $n - 1$ \\ \hline
      $so(n \text{ odd})$ &  3, 7, 11, \ldots, $2 n - 3 $\\ \hline
      $sp(2 n)$ & 3, 7, 11, \ldots, $4 n - 1$ \\ \hline
      $\mathfrak{g}_2$ &  3, 11 \\  \hline
      $\mathfrak{f}_4$ &  3, 11, 15, 23 \\ \hline
      $\mathfrak{e}_6$ &  3, 9, 11, 15, 17, 23 \\ \hline
      $\mathfrak{e}_7$ &  3, 11, 15, 19, 23, 27, 35 \\ \hline
      $\mathfrak{e}_8$ &  3, 15, 23, 17, 35, 39, 47, 59 \\ \hline
    \end{tabular}
  \end{center}

  We observe that the number of generators (or the dimension of primitive subspace) coincides with the rank of every algebra in question. In particular, the sum of Betti numbers is
  \[ b_0 + b_1 + \ldots + b_{top} = P_G(1) = 2^\text{rank}\]
  
  What does this mean for the multiplicities of spinor subspaces? The sum of Betti numbers is the total dimension of the space of invariant antisymmetric tensors (of arbitrary rank). For even $\dim (\mathfrak{g})$, it is also the dimension of the space invariant operators built from such tensors and acting on spinor--of--adjoint representation. This produces a lower bound to the multiplicity of unique irreducible component in $\Spin(\ad)$:
  \[ \mu_{irrep} (\Spin(\ad(\mathfrak{g})))^2 \geqslant 2^{\text{rank}(\mathfrak{g})}\ (\text{even }\dim \mathfrak{g})\]
  By consulting the table of results at the beginning of the paper, \textbf{we observe that this bound is sharp}. (Recall that, for simple Lie algebras, $\dim (\mathfrak{g})$ and $\text{rank} (\mathfrak{g})$ have the same parity). The analogous result for odd--dimensional Lie algebras reads
  \[ \mu_{irrep} (\Spin(\ad(\mathfrak{g})))^2 \geqslant \frac{1}{2} 2^{\text{rank}(\mathfrak{g})} \ (\text{odd }\dim \mathfrak{g}) \]
  because of Hodge duality subtlety. Once again, \textbf{we observe from examples that this bound is sharp}. We repeat these sharpness results together, for clarity:
  \begin{tcolorbox}[colback=white]
    \[ \mu_{irrep} (\Spin(\ad(\mathfrak{g})))^2 = \frac{2^{\text{rank}(\mathfrak{g})}}{2^{\dim \mathfrak{g}\!\!\! \mod 2}}\]
\end{tcolorbox}
  Therefore, the unusually large multiplicity of spinor--of--adjoint representations is \textit{explained} by cohomology considerations: their irreducible components, unique in type, sit in such representations with just enough multiplicity to host all the antisymmetric tensors as invariant operators, and not a single copy more. We conclude with satisfaction that this multiplicity can therefore be considered a phenomenon of topological nature.

\section{Conclusion}

In this work, we were concerned with the properties of spinor--of--adjoint representations f simple Lie algebras in the light of Vogel's universality theory. We defined these representations as $2^{\lfloor \frac{\dim \mathfrak{g}}{2}\rfloor}$--dimensional spinor representations of $so(\mathfrak{g})$ for every simple Lie algebra $\mathfrak{g}$ endowed with Killing metric. These representations are then made into $\mathfrak{g}$ representations with the help of adjoint action $\ad: \mathfrak{g} \rightarrow so(\mathfrak{g})$. We have computed the list of irreducible decompositions of such representations; our main findings are
\begin{itemize}
\item All such representations contain irreducible subrepresentations of only one kind; for classical algebras, it is ``the tallest ladder'' representation.
\item The multiplicity of this irreducible component in spinor--of--adjoint is $2^{\lfloor \frac{\text{rank }\mathfrak{g}}{2} \rfloor}$; in particular, the irreducible component has dimension $2^{\lfloor\frac{\dim \mathfrak{g}}{2}\rfloor - \lfloor\frac{\text{rank }\mathfrak{g}}{2} \rfloor}$ (always a power of two).
\item The uniformity of irreducible decomposition for spinor--of--adjoints can be derived from general properties of $\Gamma$--matrices: there is more or less explicit recursive procedure for reduction of Casimir operators acting on these representations to scalar multipliers.
\item For quadratic Casimirs this procedure yields an $(\alpha,\beta,\gamma)$--formula:
    \[ C_2 (\Spin(\ad)) = - \frac{(\alpha+\beta+\gamma)(\alpha+2\beta+2\gamma)(2\alpha+\beta+2\gamma)(2\alpha+2\beta+\gamma)}{\alpha \beta \gamma}\]
\item The multiplicity of irreducible components is explained by action of invariant operators, which in case of spinor--of--adjoints come from invariant elements in $\bigwedge{}^\bullet \mathfrak{g}$. This yields an explicit formula for multiplicity in terms of Betti numbers of groups:
  \[ \mu^2 = \frac{b_0 + b_1 + \ldots + b_{\dim \mathfrak{g}}}{2^{\dim\mathfrak{g}\!\!\! \mod 2}}\]
\end{itemize}

The peculiar properties of spinor--of--adjoint representations are sharply different from what one would expect from experience with tensor--sector universality. One can ask a number of puzzling questions just by looking at our findings. Already the very first formula for the total dimension of spinor--of--adjoint representation has a bizarre form
\[ 2^{\lfloor - \frac{(\alpha  + 2 \beta + 2\gamma)(2\alpha + \beta + 2\gamma)(2\alpha + 2\beta + \gamma)}{ 2 \alpha \beta \gamma}\rfloor}\]
None of the known tensor--sector formulas contain the function $2^x$ or even more unusual one $\lfloor x \rfloor$. This calls for an extension of our familiar idea of universality; for example, one could ask if such functions should now be included among the building blocks of $(\alpha,\beta,\gamma)$--formulas. Previously such formulas were understood exclusively as rational expressions. However, one must be wary of possible ``conceptual hyperextension'' when looking for a proper class of universal formulas. After all, the universal parameters range over the discrete set of (isomorphism classes of) simple Lie algebras, and by stuffing a potential universal formula with a sufficient number of ``step functions'' $\vartheta(f(\alpha,\beta,\gamma) - f_0)$ it is possible to fit it to an arbitrary data. That would render the idea of universality essentially vacuous. We therefore would like to exclude such functions from the class of ``admissible universal expressions''. But the floor functions are visually very similar to step functions; if we want to look for universal formulas among the former ones but not the others, how could we justify such pickiness? A cynical solution could be to ignore all the irrational expressions as non--universal, and consequently ignore any data that could come from spinorial sector of $so(\mathfrak{g})$. On the other hand, the uniform shape of irreducible decompositions, the existence of universal formula for quadratic Casimirs, not to mention the natural ``genetics'' of spinor--of--adjoint representations suggest that these objects are still affected by universality phenomena in their own way. We call on universality practitioners to form their own opinions on this issue.
  
A very alluring continuation for the presented inquiries would be developing a universal formula for the dimension of \textit{irreducible component} for spinor--of--adjoint representations, or, even better, writing down a projector onto an irreducible subrepresentation by diagrammatic means, i.e. in terms of structure constants and $\Gamma$--tensors. Results in section~\ref{sec:betti} imply this boils down to writing formulas for Betti numbers of simple Lie algebras in terms of universal $\alpha,\beta,\gamma$--parameters. To this end, at least two paths are envisionable:
\begin{itemize}
\item First of all, there is a possibility of \textit{realizing} the antisymmetric invariant tensors $\omega_{ij\ldots k}\, e^i \otimes e^j \otimes \ldots \otimes e^k \in \bigwedge{}^k \mathfrak{g} \subset \bigotimes{}^k \mathfrak{g} $ in terms of structure constants. To see this is possible, observe that all the simple Lie algebras have $b_3 = 1$; this is due to the fact an invariant tensor of rank $3$ is given by structure constants $f_{ijk}$ cast to an appropriate tensor space. It would be interesting to study the action of the corresponding invariant operator $f^{ijk} \Gamma_i \Gamma_j \Gamma_k$ on the spinor--of--adjoint space and to look for similar expressions for generators of higher degrees $\omega_5$, $\omega_7$, \ldots
\item Second, even without matching antisymmetric invariant tensors with diagrammatic expressions, there is still a possibility of \textit{deriving} universal formulas for Betti numbers by means other than counting what we can build. Actually, if we allow arbitrary expressions in such formulas, there is an easy ``Hodge--theoretic'' formula that expresses Betti numbers by definition:
    \begin{lrbox}{\asydetbox}
  \begin{asy}
unitsize(0.7pt);
    draw((-10,0)--(195,0));
    label("$\frac{\partial}{\partial \lambda} \det \Big( \lambda - $", (30,20));
    label("$\Big)$",(193,20));
    label("$\det \Big( \lambda - $",(20,-20));
    label("$\Big)$",(173,-20));
    
    draw((80,5)--(90,5)--(90,40)--(80,40)--cycle);
    label("\tiny$\wedge$",(85,23));
    for (int i=1; i<=4; i=i+1) {
      draw((70,5+5*i)--(80,5+5*i));
      draw((90,5+5*i)--(100,5+5*i));
    }
    draw((60,-5)--(70,-5)--(70,-40)--(60,-40)--cycle);
    label("\tiny$\wedge$",(65,-23));  
    for (int i=1; i<=4; i=i+1) {
      draw((50,-5-5*i)--(60,-5-5*i));
      draw((70,-5-5*i)--(80,-5-5*i));
    }

    draw(arc((80,33),(80,38),(80,28)));
    fill(circle((75,33),1));  
    draw(arc((90,33),(90,28),(90,38)));
    fill(circle((95,33),1));
    //draw((80,40)--(90,40));
    draw((70,33)--(75,33));
    draw((95,33)--(100,33));
    draw(arc((60,-33),(60,-28),(60,-38)));
    fill(circle((55,-33),1));  
    draw(arc((70,-33),(70,-38),(70,-28)));
    fill(circle((75,-33),1));
    //draw((60,-40)--(70,-40));
    draw((50,-33)--(55,-33));
    draw((75,-33)--(80,-33));

    draw((100,5)--(110,5)--(110,40)--(100,40)--cycle);
    label("\tiny$\wedge$",(105,23));
    for (int i=1; i<=5; i=i+1) {
      draw((110,7.5+5*i)--(120,7.5+5*i));
    }
    draw((80,-5)--(90,-5)--(90,-40)--(80,-40)--cycle);
    label("\tiny$\wedge$",(85,-23));  
    for (int i=1; i<=5; i=i+1) {
      draw((90,-7.5-5*i)--(100,-7.5-5*i));
    }

    label("$-$",(128,20));
    label("$-$",(108,-20));

    draw((145,5)--(155,5)--(155,35)--(145,35)--cycle);
    label("\tiny$\wedge$",(150,20));
    for (int i=1; i<=3; i=i+1) {
      draw((135,5+5*i)--(145,5+5*i));
      draw((155,5+5*i)--(165,5+5*i));
    }
    draw((125,-5)--(135,-5)--(135,-35)--(125,-35)--cycle);
    label("\tiny$\wedge$",(130,-20));  
    for (int i=1; i<=3; i=i+1) {
      draw((115,-5-5*i)--(125,-5-5*i));
      draw((135,-5-5*i)--(145,-5-5*i));
    }

    draw(arc((135,30),(135,35),(135,25),CW));
    fill(circle((140,30),1));  
    draw(arc((165,30),(165,25),(165,35),CW));
    fill(circle((160,30),1));
    draw((145,30)--(140,30));
    draw((160,30)--(155,30));
    draw(arc((115,-30),(115,-25),(115,-35),CW));
    fill(circle((120,-30),1));  
    draw(arc((145,-30),(145,-35),(145,-25),CW));
    fill(circle((140,-30),1));
    draw((125,-30)--(120,-30));
    draw((140,-30)--(135,-30));

    draw((165,5)--(175,5)--(175,40)--(165,40)--cycle);
    label("\tiny$\wedge$",(170,23));
    for (int i=1; i<=5; i=i+1) {
      draw((175,7.5+5*i)--(185,7.5+5*i));
    }
    draw((145,-5)--(155,-5)--(155,-40)--(145,-40)--cycle);
    label("\tiny$\wedge$",(150,-23));  
    for (int i=1; i<=5; i=i+1) {
      draw((155,-7.5-5*i)--(165,-7.5-5*i));
    }

  \end{asy}
  \end{lrbox}
  \[ b_k = \oint\limits_{C_0} d \log \det (\lambda - \mathrm{d} \mathrm{d}^\dagger - \mathrm{d}^\dagger \mathrm{d}) = \oint\limits_{C_0} \raisebox{-0.45\height}{\usebox{\asydetbox}} d\lambda
  \]
  This formula involves structure constants only, and is therefore ``manifestly universal''. Converting it term--by--term into an $(\alpha,\beta,\gamma)$--expression seems to be challenging though, but the existence of this formula hints there might be other expressions of the same fashion which are more suitable for this purpose.
\end{itemize}
Having said that, we also notice that a general property
\[ b_0 + b_1 + \ldots + b_{top} = P_G(1) = 2^\text{rank}\]
implies that the problem of obtaining universal formulas for Betti numbers contains the problem of universal formula for rank as a subproblem --- and in Vogel's theory the latter problem has a reputation of being considerably hard. Therefore, we can see that the decomposition of spinor--of--adjoint representations is intimately related to some of the well--known and difficult aspects of universality theory.

\section{Acknowledgments}

The author is grateful to Alexey Sleptsov and Dmitry Khudoteplov for their close attention to this project and valuable comments on draft versions of this text.

\section{LLM usage declaration}

I did not use any LLM services for any operation on all the stages of preparation of this paper.

\end{document}